\documentclass[11pt,a4paper]{article}
\PassOptionsToPackage{margin=27mm}{geometry}
\usepackage[T1]{fontenc}
\usepackage[utf8]{inputenc}
\usepackage{lmodern,microtype}
\usepackage{geometry}
\usepackage{amsmath,amssymb,amsthm,mathtools,aliascnt}
\usepackage{enumitem,needspace}
\usepackage[all,defaultlines=3]{nowidow}
\usepackage{algorithm,algpseudocode}
\newcounter{coverstep}
\usepackage[section]{placeins}
\usepackage{xcolor,tikz}
\usetikzlibrary{arrows.meta,positioning,calc,fit,backgrounds,decorations.pathreplacing}
\usepackage[colorlinks=true,linkcolor=blue!45!black,citecolor=blue!45!black,urlcolor=blue!45!black]{hyperref}
\usepackage[nameinlink,noabbrev]{cleveref}
\crefname{coverstep}{step}{steps}
\Crefname{coverstep}{Step}{Steps}
\hypersetup{pdftitle={An Exact Local Factor Two for Vertex Cover in Graphs Excluding a Minor},pdfauthor={Saeed Amiri, Sebastian Siebertz, Wojciech Wawrzyniak}}
\makeatletter
\def\theHALG@line{\thealgorithm.\arabic{ALG@line}}
\makeatother
\setlist{itemsep=3pt,topsep=5pt}
\newtheoremstyle{paper}{9pt}{9pt}{\itshape}{} {\bfseries}{.}{.6em}{}
\theoremstyle{paper}
\newtheorem{theorem}{Theorem}[section]
\newaliascnt{lemma}{theorem}
\newtheorem{lemma}[lemma]{Lemma}
\aliascntresetthe{lemma}
\newtheorem{fact}{Fact}
\newaliascnt{proposition}{theorem}
\newtheorem{proposition}[proposition]{Proposition}
\aliascntresetthe{proposition}
\newaliascnt{corollary}{theorem}
\newtheorem{corollary}[corollary]{Corollary}
\aliascntresetthe{corollary}
\theoremstyle{definition}
\newaliascnt{remark}{theorem}

\aliascntresetthe{remark}

\newcommand{\VC}{\operatorname{vc}}
\newcommand{\doi}[1]{\href{https://doi.org/#1}{\nolinkurl{doi:#1}}}

\definecolor{ownerblue}{HTML}{254E70}
\definecolor{coverorange}{HTML}{C9782B}
\definecolor{freegreen}{HTML}{347A58}
\definecolor{lightblue}{HTML}{E8F0F6}
\definecolor{lightorange}{HTML}{FBF0E4}
\tikzset{vertex/.style={circle,draw=black!70,fill=white,minimum size=5.5mm,inner sep=0pt},selected/.style={vertex,fill=coverorange!22,draw=coverorange!90!black},representative/.style={selected,draw=black,line width=1.4pt},owner/.style={vertex,fill=ownerblue,draw=ownerblue,text=white,minimum size=7mm},free/.style={vertex,fill=freegreen!15,draw=freegreen},edge/.style={draw=black!65,line width=.65pt},support/.style={draw=ownerblue,line width=1.5pt},arrow/.style={-{Latex[length=2mm]},line width=.7pt},box/.style={draw=ownerblue!60,fill=lightblue,rounded corners=2pt,align=center,inner sep=7pt,font=\small}}
\title{An Exact Local Factor Two for Vertex Cover\\in Graphs Excluding a Minor}
\author{Saeed Amiri\\{\small Independent researcher} \and Sebastian Siebertz\\{\small University of Bremen} \and Wojciech Wawrzyniak\\{\small Adam Mickiewicz University, Pozna\'n}}
\date{}
\begin{document}
\pagenumbering{roman}
\maketitle
\begin{abstract}
For every fixed graph~$F$, we give a deterministic constant-round broadcast CONGEST algorithm that finds a vertex cover of size at most twice the fractional vertex-cover optimum on every graph excluding~$F$ as a minor.
In particular, on planar graphs we obtain an exact factor two without a degree bound or an embedding. This factor is optimal for deterministic constant-round algorithms, already on cycles.

\end{abstract}
\tableofcontents
\clearpage
\pagenumbering{arabic}
\section{Introduction}

Vertex cover is one of the basic problems in approximation algorithms, and it also gives a particularly clear example of the difference between central and distributed computation.
A \emph{vertex cover} is a set of vertices that contains at least one endpoint of every edge, while
a \emph{matching} is a set of edges no two of which share an endpoint.
We write~$\VC(G)$ for the minimum size of a vertex cover of~$G$.
Deciding whether~$\VC(G)\le k$ is one of Karp's NP-complete problems~\cite{Karp1972}.
The classical central algorithm attributed to Gavril and Yannakakis takes both endpoints of a maximal matching~\cite[Section~2]{AstrandEtAl2009}. This gives a factor-two approximation, since the endpoints cover every edge and any cover must contain at least one endpoint of every matching edge.
In a distributed network, finding a maximal matching deterministically requires~$\Omega(\log^* n)$ rounds even on $n$-vertex cycles, by Linial's lower bound for 3-coloring cycles~\cite{Linial1992}. Indeed, on a consistently oriented cycle we can color the tail and head of each matching edge with colors one and two, respectively, and all unmatched vertices with color three.
For vertex cover itself, Kuhn, Moscibroda, and Wattenhofer~\cite{KuhnMoscibrodaWattenhofer2016} showed that on general graphs, no constant-round algorithm in the LOCAL model can achieve a constant-factor approximation, even with randomization and unbounded message sizes.
In this work we aim to identify graph classes on which a constant-factor approximation to minimum vertex cover is possible in a constant number of rounds. For example, can a deterministic constant-round algorithm achieve factor two on planar graphs, and more generally on graphs excluding a fixed minor?
We ask this question in the broadcast CONGEST model of distributed computing, where in each synchronous round every vertex sends the same message of at most~$\mathcal O(\log n)$ bits to all its neighbors, and~$n$ is the number of vertices.

For bounded-degree graphs, {\AA}strand, Flor{\'e}en, Polishchuk, Rybicki, Suomela, and Uitto~\cite{AstrandEtAl2009} obtained factor two by computing a maximal fractional matching in the port-numbering model. Such a matching gives weights to edges, with at most one unit of weight incident to each vertex. By maximality, every edge has an endpoint with one full unit. These vertices form a factor-two cover by the classical argument of Bar-Yehuda and Even~\cite{BarYehudaEven1981}. The round bound of {\AA}strand et al. depends on the maximum degree, which can be arbitrarily large even on planar graphs.
Factor two is sharp for deterministic constant-round algorithms, already on cycles~\cite{CzygrinowHanckowiakWawrzyniak2008,LenzenWattenhofer2008}.

A different approach reduces the problem to a graph of bounded degree. Its guarantee depends on the arboricity of the graph, the minimum number of forests whose union contains all its edges. For fixed arboricity and fixed~$\varepsilon>0$, Solomon~\cite{Solomon2018} gives a deterministic constant-round $(2+\varepsilon)$-approximation for minimum vertex cover. The algorithm selects all vertices of degree at least a fixed threshold. A $t$-approximation on the remaining graph then yields a $(t+\varepsilon)$-approximation on the original graph.
After the high-degree vertices announce themselves, each vertex in the remaining graph has only a bounded number of neighbors there. It can therefore simulate a round of $\mathcal O(\log n)$-bit addressed messages by broadcasting one short list. The bounded-degree algorithms~\cite{AstrandEtAl2009,AstrandSuomela2010} then give factor~$2+\varepsilon$ in constant broadcast CONGEST time.

In this work we measure the size of our cover against the fractional lower bound on~$\VC(G)$. Let~$\tau(G)$ denote the optimum of the usual fractional relaxation of vertex cover:
\[
 \tau(G)=\min\left\{\sum_{v\in V(G)}x_v:
 x_u+x_v\ge1\text{ for every }uv\in E(G),\quad x_v\ge0\right\}.
\]
The indicator vector of any vertex cover is feasible for this relaxation, so~$\tau(G)\le\VC(G)$.
The same reduction as discussed above gives a cover of size at most~$(2+\varepsilon)\tau(G)$, as we show in \Cref{prop:baseline}.
The degree threshold, and hence the round bound of this reduction, depends on~$\varepsilon$.
Observe that this construction can exceed~$2\tau(G)$ for every fixed degree threshold~$T>2$.
To see this, choose an integer~$k\ge T$ and subdivide each edge of a $k$-leaf star once.
Only the center reaches the threshold, and deleting it leaves~$k$ disjoint edges.
A maximal fractional matching assigns weight one to each of these edges, so the construction selects both endpoints of each edge as well as the center, for a total of~$2k+1$ vertices.
The disjoint edges give a lower bound of~$k$ on~$\tau(G)$, and the~$k$ subdivision vertices form a cover, so~$\tau(G)=k$.
Removing any one subdivision vertex brings the cover down to~$2k=2\tau(G)$, since the center and the leaf on that arm still cover its two edges.
We use exchanges of this kind to reach the exact bound (\Cref{subsec:subdivided-star}).

Chang~\cite{Chang2023} presented a deterministic $(1+\varepsilon)$-approximation to the integral optimum~$\VC(G)$ on graphs excluding a fixed minor in~$\mathcal O(\log^* n)$ CONGEST rounds for fixed~$0<\varepsilon<1/2$.
In \Cref{prop:chang-fractional}, we apply Hochbaum's coloring bound~\cite{Hochbaum1983} to compare~$\VC(G)$ with~$\tau(G)$. For a suitable fixed~$\varepsilon$, Chang's algorithm then yields an approximation factor strictly below two with respect to~$\tau(G)$ in~$\mathcal O(\log^* n)$ broadcast CONGEST rounds.
Our main result gives a much stronger round bound, achieving factor two with respect to~$\tau(G)$ in a constant number of broadcast CONGEST rounds.

To state our result for all excluded minors at once, we fix a rational~$a\ge1$ and write~$\mathcal C_a$ for the class of graphs whose nonempty minors~$J$ satisfy
\begin{equation}\label{eq:density}
 |E(J)|\le a|V(J)|.
\end{equation}
A minor is obtained by deleting vertices or edges and by contracting edges, with loops and parallel edges removed after contraction.
Every class excluding a fixed minor is contained in some~$\mathcal C_a$, by the classical density bound of Mader~\cite{Mader1967}.
We prove the following main theorem.

\begin{theorem}\label{thm:main}
For every fixed rational~$a\ge1$, there is a deterministic broadcast CONGEST algorithm that returns a vertex cover~$C$ satisfying
\[
 |C|\le2\tau(G)
\]
on every graph~$G\in\mathcal C_a$ in~$\mathcal O_a(1)$ rounds.
The algorithm requires no embedding, degree bound, auxiliary decomposition, or knowledge of the number of vertices.
\end{theorem}

As usual, vertices have distinct nonnegative integer identifiers encoded in~$\mathcal O(\log n)$ bits, and the parameter~$a$ is fixed for the graph class when the algorithm is chosen.
The constant in the round bound may be large, but it depends only on~$a$.
The algorithm achieves factor two exactly and needs no accuracy parameter~$\varepsilon$.

\begin{corollary}\label{cor:planar}
For every fixed graph~$F$, there is a deterministic constant-round broadcast CONGEST algorithm that returns, on every $F$-minor-free graph~$G$, a vertex cover~$C$ with $|C|\le 2\tau(G)$.
In particular, this bound holds on planar graphs.
\end{corollary}

Planar graphs belong to~$\mathcal C_3$, so the planar case follows directly from the theorem.

The factor of two is optimal for deterministic constant-round algorithms on planar graphs, even in the LOCAL model and even with respect to the integral optimum.
On a cycle of length~$n$, the minimum vertex cover has size~$\lceil n/2\rceil$ and the maximum independent set has size~$\lfloor n/2\rfloor$.
For any fixed~$0<\varepsilon<1$, the complement of a $(2-\varepsilon)$-approximate vertex cover would therefore have size at least~$n-(2-\varepsilon)\lceil n/2\rceil\ge\varepsilon n/2-1$.
On sufficiently long cycles this independent set has size at least a fixed fraction of the optimum, which contradicts the deterministic constant-round lower bound for maximum independent set on cycles~\cite{CzygrinowHanckowiakWawrzyniak2008,LenzenWattenhofer2008}.

\paragraph{The algorithm.}
In the first step, our algorithm selects all vertices of degree at least~$T$, a threshold that depends only on~$a$.
Let~$H$ be the set of these high-degree vertices and let~$L=V(G)\setminus H$.
Next, it computes a maximal fractional matching on the bounded-degree graph~$G[L]$ to find a cover~$S$ of the remaining edges. The sum of the matching weights at a vertex is its \emph{load}. A vertex belongs to~$S$ exactly when its load is one. Every remaining edge has an endpoint in~$S$, since otherwise its matching weight could be increased. Together, $H$ and~$S$ cover~$G$.

We call a vertex of~$H$ a \emph{leader} if fewer than~$T/2$ of its neighbors in~$L$ have load zero. Each leader coordinates local exchanges and remains in the cover. An exchange replaces vertices of~$S$ with all their previously unselected neighbors.
To compare the allowed exchanges, the leader computes the saving as the number of vertices it would remove minus the number of distinct neighbors it would add. It chooses the option with the largest saving, which is at least zero because doing nothing is always allowed.
Each leader broadcasts either three integers describing its choice or a flag for the empty choice. From this message and nearby identifiers, each vertex considered for removal can tell whether it should leave the cover. When the leaders act together, no two vertices chosen for removal are adjacent, so every edge remains covered. Since different leaders remove different vertices and any shared neighbor is added only once, the cover never becomes larger.

\paragraph{The idea of the proof.}
We first ask how much of the cost of selecting~$H$ is already accounted for by the fractional matching.
The fractional matching on~$G[L]$ has weight at least~$|S|/2$, since each vertex of~$S$ has incident weight one and each edge is counted at most twice.
The density bound and Hall's theorem give a matching from the nonleaders in~$H$ to distinct zero-load neighbors in~$L$ (\Cref{lem:base-bound}). The algorithm computes its fractional matching only on~$G[L]$. In the proof, giving each edge of the additional matching weight one extends that fractional matching to~$G$.
If at least half of~$H$ are nonleaders, the extended matching has weight at least~$(|S|+|H|)/2$. Its weight is at most~$\tau(G)$ by weak duality, so the initial cover already satisfies the bound.

If the initial cover is too large, then many selected vertices close to~$H$ can be used in an exchange.
We form clusters of one or two low-degree vertices, each with one candidate for removal. If a saturated neighbor of a leader must stay to cover an edge to a zero-load vertex, we follow an edge that received positive weight in the first phase and look for a candidate at its other endpoint.

The minor-density bound explains why these individually safe exchanges give enough total saving.
After discarding candidates with too many candidate neighbors, we assign each remaining candidate set to a neighboring leader, its owner. By comparing owner identifiers, we keep a collection in which adjacent sets have the same owner.
Along a path of decreasing owner identifiers, each candidate has a different owner. Contracting such a path gives a vertex adjacent to every owner on the path. The minor-density bound limits how many disjoint paths can each have more than~$a$ owners. Every candidate that passed the degree test is within bounded distance of such a path or of a candidate we keep.
An owner can then choose an independent set containing at least a fixed fraction of its remaining candidates.
The same density bound limits how many neighbors the owners must add in total, so the exchanges save enough to leave a cover of size at most~$2\tau(G)$.
\medskip

In our earlier work on domination~\cite{AmiriSiebertzWawrzyniak2026}, the rounding step saved enough vertices to offset the error from solving the fractional problem approximately.
The same argument does not give an exact factor two for vertex cover: on disjoint edges, an optimal fractional cover can assign~$1/2$ to every vertex, and rounding at~$1/2$ selects every vertex, exactly~$2\tau(G)$.
There is then no uniform saving in the rounding step to pay for an approximate fractional solution.
Here the bounded-degree algorithm already achieves factor two on~$G[L]$.
The extra cost comes from selecting all of~$H$, and we bound it by extending the fractional matching and counting the savings from exchanges.
Both proofs use contractions around owners. In the domination algorithm, contracting stars bounds the number of candidates shared by many owners.
For vertex cover, contracting each owner together with its eligible clusters bounds the total number of neighbors charged to the exchanges.

\paragraph{Related work.}
The bounded-degree algorithm of {\AA}strand et al.~\cite{AstrandEtAl2009} found a maximal fractional matching in~$\mathcal O(\Delta^2)$ rounds and used only two bits per message. It ran in the anonymous port-numbering model, where a vertex can send a different message to each neighbor.
{\AA}strand and Suomela~\cite{AstrandSuomela2010} later gave a 2-approximation for weighted vertex cover in the port-numbering model. For known bounds~$\Delta$ on the degree and~$W$ on the positive integer weights, their algorithm takes~$\mathcal O(\Delta+\log^*W)$ rounds. Their anonymous broadcast algorithm achieves the same factor in $\mathcal O(\Delta^2+\Delta\log^*W)$ rounds, or $\mathcal O(\Delta^2)$ for unit weights.

Wiese and Kranakis~\cite{WieseKranakis2008} gave a constant-round factor-two algorithm on unit disk graphs when each vertex knows its position in the plane. For graphs excluding~$K_{2,t}$ as a minor, Bonamy, Gavoille, Picavet, and Wesolek~\cite[Theorem~4.4]{BonamyEtAl2025} gave a deterministic $t$-approximation in three LOCAL rounds for every integer~$t\ge2$. In particular, their result gives factor two on forests.

G{\"o}{\"o}s, Hirvonen, and Suomela~\cite{GoosHirvonenSuomela2017} proved an $\Omega(\Delta)$ lower bound for maximal fractional matching in LOCAL when the round bound is independent of~$n$. The simulation of Dahal and Suomela~\cite[Lemma~3.1]{DahalSuomela2024} gives the same lower bound for deterministic algorithms on trees.
We avoid this dependence on the input degree by computing a maximal fractional matching only after we remove the high-degree vertices. For vertex cover itself, G{\"o}{\"o}s and Suomela~\cite{GoosSuomela2014} showed that for some fixed~$\delta>0$, a $(1+\delta)$-approximation requires~$\Omega(\log n)$ randomized LOCAL rounds even on graphs of maximum degree three with a given bipartition.

For weighted vertex cover, the achievable factor also depends on how many rounds we allow. For arboricity~$\alpha$, Faour, Fuchs, and Kuhn~\cite{FaourFuchsKuhn2022} gave a deterministic CONGEST approximation of~$2-1/\alpha+\varepsilon$ for vertex cover with polynomially bounded positive integer weights. For fixed~$0<\varepsilon<1/\alpha$, this beats factor two in polylogarithmically many rounds.
On general graphs, Bar-Yehuda, Censor-Hillel, and Schwartzman~\cite{BarYehudaEtAl2017} gave a deterministic $(2+\varepsilon)$-approximation in CONGEST whose round bound depends only on~$\Delta$ and~$\varepsilon$. Koufogiannakis and Young~\cite{KoufogiannakisYoung2011} achieved factor two in~$\mathcal O(\log n)$ randomized rounds with high probability.
Ben-Basat et al.~\cite{BenBasatEtAl2023} obtained an exact factor two for polynomially bounded positive integer weights in $\mathcal O(\log n)$ deterministic CONGEST rounds, given~$n$ and a bound on the weights.
Davies-Peck~\cite{DaviesPeck2026} obtained a $(2+\varepsilon)$-approximation for minimum-weight vertex cover with high probability in $\mathcal O(\log n/(\log\log n)^2)$ randomized LOCAL rounds for fixed~$0<\varepsilon<1$.

\paragraph{Organization.}
In \Cref{sec:preliminaries} we introduce the broadcast model and present the algorithm, illustrating its three steps on a subdivided star.
We begin the proof of \Cref{thm:main} by constructing a fractional matching on the bounded-degree subgraph in \Cref{sec:packing}. We use its weight to bound the excess in the initial cover and its first-phase edges to identify candidates for removal. We then show how the leaders coordinate the local exchanges to recover this excess.
In \Cref{sec:discussion} we compare our approach with degree reduction alone and give a direct algorithm for forests.

\section{Model and algorithm}\label{sec:preliminaries}

All graphs are finite and undirected, with no loops or parallel edges.
For a vertex~$v$, write~$N_G(v)$ for its open neighborhood and~$\deg_G(v)=|N_G(v)|$ for its degree.
For a set \mbox{$X\subseteq V(G)$}, let~$N_G(X)=\bigcup_{v\in X}N_G(v)$, so this set may meet~$X$. Write~$G[X]$ for the subgraph induced by~$X$.

We work in the broadcast CONGEST model, where each vertex of~$G$ is a processor and each edge is a bidirectional communication link.
Communication proceeds in synchronous rounds.
In each round, every vertex uses its current local state to choose one message of~$\mathcal O(\log |V(G)|)$ bits and sends the same message to all its neighbors.
By the end of the round, it receives a separate message on each incident link and can use these messages to update its state for the next round.
Local computation is unrestricted, and running time is measured by the number of communication rounds.
For background on synchronous distributed graph algorithms and the CONGEST model, see Hirvonen and Suomela~\cite[Chapters~4--5]{HirvonenSuomelaDA2020}.

A fractional matching~$y$ assigns each edge~$e$ a nonnegative weight~$y_e$.
The load~$\ell_y(v)=\sum_{e\ni v}y_e$ of a vertex~$v$ is the total weight on its incident edges.
Feasibility requires~$\ell_y(v)\le1$ at every vertex. A vertex is saturated if its load is one.
A feasible fractional matching is maximal if no edge weight can be increased while preserving feasibility. Equivalently, every edge has a saturated endpoint.

\subsection{The algorithm}\label{sec:overview}

We first select the high-degree vertices so that we can cover the remaining edges using a fractional matching on a bounded-degree graph.
Selecting every high-degree vertex can make this initial cover larger than~$2\tau(G)$. We use local exchanges to recover the excess while keeping every edge covered.

\begin{algorithm}[H]
\caption{Vertex cover in broadcast CONGEST}\label{alg:vertex-cover}
\algrenewcommand\algorithmicrequire{\textbf{Input}}
\algrenewcommand\algorithmicensure{\textbf{Output}}
\algrenewcommand\alglinenumber[1]{\hyperlink{step-detail-#1}{\textbf{#1.}}}
\begin{algorithmic}[1]
\Require Graph~$G\in\mathcal C_a$, with the even threshold~$T\ge4a$ fixed as in \Cref{sec:main-proof}.
\Ensure A vertex cover~$C'$ of~$G$ with~$|C'|\le2\tau(G)$.
\State \refstepcounter{coverstep}\label{step:high-degree}$H\gets\{v\in V(G):\deg_G(v)\ge T\}$, \quad $L\gets V(G)\setminus H$.
\State \refstepcounter{coverstep}\label{step:matching}$(y,F)\gets\Call{BoundedDegreeFractionalMatching}{G[L]}$ \hfill (\Cref{alg:bounded-degree-matching})
\Statex \hspace{\algorithmicindent}$S\gets\{v\in L:\ell_y(v)=1\}$, \quad $C_0\gets H\cup S$.
\Statex \hspace{\algorithmicindent}$U_0\gets\{v\in L\setminus S:\ell_y(v)=0\}$, \quad $U_+\gets\{v\in L\setminus S:\ell_y(v)>0\}$.
\State \refstepcounter{coverstep}\label{step:exchanges}$R\gets\Call{ChooseRemovals}{G,H,S,U_0,U_+,F}$ \hfill (\Cref{sec:candidates,sec:exchange})
\Statex \hspace{\algorithmicindent}\Return $(C_0\setminus R)\cup(N_G(R)\cap U_+)$.
\end{algorithmic}
\end{algorithm}

\leavevmode\hypertarget{step-detail-1}{}%
Each vertex broadcasts its identifier and whether it belongs to~$H$, so every vertex in~$L$ knows its neighbors in~$G[L]$.

\leavevmode\hypertarget{step-detail-2}{}%
In the second step we assign weights to the edges of~$G[L]$ in phases to obtain a maximal fractional matching~$y$. By maximality, every remaining edge has a saturated endpoint, so adding the saturated vertices~$S$ to~$H$ gives a cover~$C_0$ of~$G$. For the exchanges we also keep the set~$F$ of edges with positive weight after the first phase.

\leavevmode\hypertarget{step-detail-3}{}%
Among the vertices outside~$C_0$, the sets~$U_0$ and~$U_+$ distinguish zero load from positive load. In the third step we use~$F$ to find candidates in~$S$ that have no neighbor in~$U_0$. We choose an independent set~$R$ of these candidates, so no edge has both endpoints removed. To keep every edge covered, we need only add the neighbors of~$R$ in~$U_+$.
The cover gets smaller when we remove more vertices than we add. The exchanges never enlarge the cover, and if~$|C_0|>2\tau(G)$, they save at least the excess. Thus the final cover has size at most~$2\tau(G)$.

\Needspace{15\baselineskip}
\subsection{A subdivided star}\label{subsec:subdivided-star}

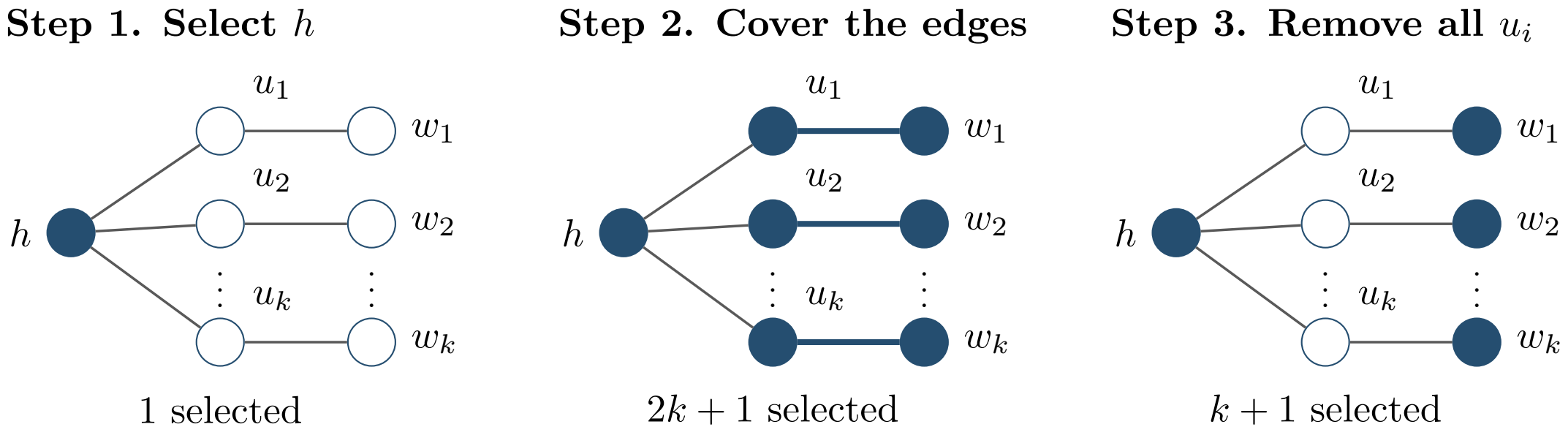
\begin{figure}[!ht]
\centering
\begin{tikzpicture}[x=1cm,y=1cm,font=\small,
  chosen/.style={circle,draw=ownerblue,fill=ownerblue,minimum size=4.3mm,inner sep=0pt},
  omitted/.style={chosen,fill=white},
  matched/.style={draw=ownerblue,line width=1.5pt}]
\foreach \panelx/\middle/\leafstyle/\branchstyle/\heading/\total in {
  0/omitted/omitted/edge/{Step 1. Select $h$}/1,
  5.0/chosen/chosen/matched/{Step 2. Cover the edges}/{2k+1},
  10.0/omitted/chosen/edge/{Step 3. Remove all $u_i$}/{k+1}}{
  \begin{scope}[xshift=\panelx cm]
  \node[anchor=west,inner sep=0pt,font=\small\bfseries] at (-.60,1.87) {\heading};
  \node[chosen,label=left:$h$] (centre) at (0,0) {};
  \foreach \i/\y in {1/.92,2/.08,k/-.99}{
    \node[\middle,label=above right:{$u_{\i}$}] (mid) at (1.35,\y) {};
    \node[\leafstyle,label=right:{$w_{\i}$}] (leaf) at (2.72,\y) {};
    \draw[edge] (centre)--(mid);
    \draw[\branchstyle] (mid)--(leaf);
  }
  \node[font=\scriptsize] at (1.35,-.41) {$\vdots$};
  \node[font=\scriptsize] at (2.72,-.41) {$\vdots$};
  \node at (1.35,-1.60) {$\total$ selected};
  \end{scope}
}
\end{tikzpicture}
\caption{The three steps on a subdivided star. Filled vertices are selected. The bold edges in Step~2 have matching weight one.}
\label{fig:subdivided-star}
\end{figure}

Consider the subdivided star in \Cref{fig:subdivided-star}, with center~$h$ and~$k\ge T$ branches~$h u_i w_i$.
We first select~$h$. This leaves~$k$ disjoint edges~$u_iw_i$, so maximality forces weight one on each edge and we select both endpoints.
The initial cover has size~$2k+1$, one more than~$2\tau(G)$. Indeed, the disjoint edges give~$\tau(G)\ge k$, and the~$k$ middle vertices form a cover.
In the third step the middle vertices are pairwise nonadjacent candidates with the same owner~$h$. The center can therefore choose all of them at once. Both neighbors of each~$u_i$ remain selected, so removing all~$k$ middle vertices gives the largest possible saving for this owner. Even one removal suffices to reach~$2\tau(G)$.

\section{Analysis}\label{sec:analysis}

To prove \Cref{thm:main}, we compare the excess in the initial cover with the saving from the exchanges. We use the fractional matching twice in this comparison. Its total weight bounds how much we need to save, and the edges used in its first phase help us find candidates for removal. Once we have enough candidates, we show how the leaders can realize the required saving simultaneously.

\subsection{Fractional matching in bounded-degree graphs}\label{sec:packing}

\Cref{step:matching} runs on~$G[L]$, the subgraph induced by the low-degree vertices. Let~$\Delta$ be a fixed upper bound on its maximum degree. We can take~$\Delta=T-1$.
We use the construction of {\AA}strand et al.~\cite{AstrandEtAl2009}, who call a feasible fractional matching a packing. We build the matching in phases. Each phase uses part of the remaining capacity at a vertex and passes the edges that still need a saturated endpoint to the next phase. We describe one phase first, then the extra property needed in the first phase, before combining the weights in \Cref{alg:bounded-degree-matching}.

\subsubsection{The double-cover construction}\label{subsec:half-integral-step}

We say that a fractional matching is \emph{half-integral} if every edge has weight in~$\{0,\tfrac12,1\}$.
To obtain a half-integral matching on a graph~$J$, we use an ordinary matching in its bipartite double cover. The double cover has a left copy~$v_{\mathrm L}$ and a right copy~$v_{\mathrm R}$ of each vertex~$v$.
Each edge~$uv$ of~$J$ gives two edges in the double cover, $u_{\mathrm L}v_{\mathrm R}$ and~$v_{\mathrm L}u_{\mathrm R}$.
Each vertex simulates both of its copies. The proposal procedure of \Cref{lem:short-augmentations} can therefore use the left and right labels while all messages travel along edges of~$J$.

We take a maximal matching~$M$ in the double cover and use it to assign weights to the edges of~$J$. Each copy of~$uv$ in~$M$ contributes~$1/2$ to the weight~$z_{uv}$, giving
\[
z_{uv}=
\begin{cases}
 0       & \text{if neither copy of \(uv\) belongs to \(M\)},\\
 \tfrac12 & \text{if exactly one copy belongs to \(M\)},\\
 1       & \text{if both copies belong to \(M\)}.
\end{cases}
\]
\begin{fact}\label{fact:double-cover-loads}
The weights~$z$ defined above form a half-integral matching on~$J$. At each vertex, at most two incident edges have positive weight.

If~$\ell_z(v)=0$, every neighbor of~$v$ is saturated.
If~$\ell_z(v)=\tfrac12$, exactly one edge incident to~$v$ has positive weight, and its other endpoint is saturated.
\end{fact}

\begin{proof}
Each matched copy of~$v$ contributes~$1/2$ to its load. Since~$v$ has only two copies, its load is at most one and at most two incident edges have positive weight.

Since~$M$ is maximal, no edge of the double cover joins two unmatched copies.
First suppose that~$v$ has load zero. Then both of its copies are unmatched. For each neighbor~$u$, the edges~$v_{\mathrm L}u_{\mathrm R}$ and~$u_{\mathrm L}v_{\mathrm R}$ force both copies of~$u$ to be matched, so~$u$ has load one.
Thus, if neither endpoint of an edge is saturated, neither can have load zero. Both must have load~$1/2$.

Now suppose that~$v$ has load~$1/2$, so exactly one of its copies is matched. By symmetry, we may assume that~$v_{\mathrm R}$ is matched to~$u_{\mathrm L}$ and that~$v_{\mathrm L}$ is unmatched.
Thus~$uv$ is the only edge of positive weight incident to~$v$. Since~$v_{\mathrm L}u_{\mathrm R}$ is an edge, $u_{\mathrm R}$ must also be matched. Hence~$u$ is saturated.
\end{proof}

\subsubsection{Short augmenting paths}\label{subsec:short-augmentations}

A path is \emph{$M$-augmenting} for a matching~$M$ if its endpoints are distinct and unmatched by~$M$ and its edges alternate between edges outside~$M$ and edges in~$M$.
The first and last edges are therefore outside~$M$. Exchanging the two sets of edges along the path gives a matching with one more edge.
For a path of length one, we simply add the edge. For an augmenting path~$x,a,b,y$ of length three, we remove the middle edge~$ab$ and add~$xa$ and~$by$.

The first phase starts building the fractional matching for the initial cover.
We also use its positive-weight edges to find candidates for the exchanges.
Our exchanges keep vertices of final load zero outside the cover. A saturated vertex of~$G[L]$ with such a neighbor must therefore stay in the cover. We look for a vertex to remove one edge farther away, along an edge of positive first-phase weight. If its other endpoint also has a zero-load neighbor, the double cover contains an augmenting path of length three through a matched copy of this edge (\Cref{fact:support-neighbors}).

{\AA}strand, Polishchuk, Rybicki, Suomela, and Uitto~\cite[Section~6]{AstrandEtAl2010Matching} showed how to eliminate short augmenting paths locally in a graph with a known bipartition and bounded degree. We only need to eliminate paths of lengths one and three. We start with a maximal matching. If there are augmenting paths of length three, they are shortest, and we augment along a maximal family of vertex-disjoint such paths as in the Hopcroft--Karp algorithm~\cite{HopcroftKarp1973}. We then assign the first-phase weights.

\begin{lemma}\label{lem:short-augmentations}
In a bipartite graph with a known bipartition and maximum degree at most~$\Delta$, a deterministic constant-round broadcast CONGEST algorithm can find a matching that has no augmenting path of length one or three.
The round bound depends only on~$\Delta$.
\end{lemma}

\begin{proof}
Use the given bipartition to call one side left and the other right.
Each vertex first broadcasts its identifier and numbers its incident edges from one to its degree in the bipartite graph, in a fixed local order. These numbers are its ports.
To construct a maximal matching~$M$, we use the proposal procedure of Ha{\'n}{\'c}kowiak, Karo{\'n}ski, and Panconesi~\cite{HanckowiakEtAl1998}, starting with the empty matching.
Unmatched left vertices send proposals in port order, asking one neighbor per step to add their common edge to~$M$.
An unmatched right vertex that receives proposals accepts the one from the sender with the smallest identifier, and we add the corresponding edge to~$M$.
Proposals and replies can be broadcast with the intended recipient's identifier.
After at most~$\Delta$ steps, any left vertex still unmatched has proposed to all its neighbors. These neighbors are now matched, so~$M$ is maximal.

Next choose a maximal family~$\mathcal P$ of vertex-disjoint $M$-augmenting paths of length three, and augment along all these paths.
Write~$M'$ for the resulting matching.
To check that the family can be found locally, orient each path from its unmatched left endpoint towards its unmatched right endpoint.
Its four vertices have four fixed roles: unmatched left, matched right, matched left, and unmatched right.
Give the path the tuple of the port numbers at both ends of its three edges, read in this order (\Cref{fig:augmenting-ports}).
There are at most~$\Delta^6$ possible tuples.
Suppose two paths with the same tuple share a vertex~$v$. Its side of the bipartition and its status in~$M$ determine its position on both paths. For example, a matched vertex on the right is second on both.
From that position the tuple specifies which port to follow in either direction. A port at~$v$ leads to only one neighbor, so the two paths agree at the next vertex as well. Continuing to both ends shows that the paths coincide.
We can therefore process the tuples in a fixed order, taking every path of the current tuple whose vertices have not yet been used. A vertex can check this condition from information within distance three, which takes a constant number of broadcast rounds to gather because~$\Delta$ is fixed.
The chosen paths are disjoint, and at the end every unchosen path meets a chosen one.

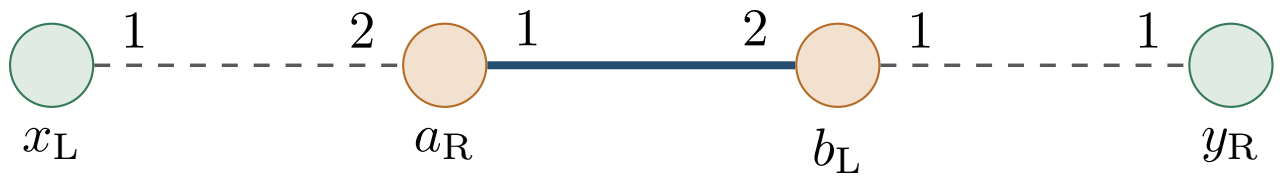
\begin{figure}[htbp]
\centering
\begin{tikzpicture}[x=2.6cm,port/.style={above=2pt,font=\small,inner sep=1pt}]
\node[free,label=below:{\small $x_{\mathrm L}$}] (x) at (0,0) {};
\node[selected,label=below:{\small $a_{\mathrm R}$}] (a) at (1,0) {};
\node[selected,label=below:{\small $b_{\mathrm L}$}] (b) at (2,0) {};
\node[free,label=below:{\small $y_{\mathrm R}$}] (y) at (3,0) {};
\draw[edge,dashed] (x) -- node[port,pos=.13] {$1$} node[port,pos=.87] {$2$} (a);
\draw[support] (a) -- node[port,pos=.13] {$1$} node[port,pos=.87] {$2$} (b);
\draw[edge,dashed] (b) -- node[port,pos=.13] {$1$} node[port,pos=.87] {$1$} (y);
\end{tikzpicture}
\caption{An augmenting path with port tuple~$(1,2,1,2,1,1)$ read from left to right. The solid edge belongs to~$M$.}
\label{fig:augmenting-ports}
\end{figure}

\FloatBarrier
Augmenting along the paths in~$\mathcal P$ leaves every previously matched vertex matched. Thus any vertex unmatched by~$M'$ was already unmatched by~$M$.
Since~$M$ is maximal, no edge joins two such vertices. This rules out an $M'$-augmenting path of length one.

Now suppose that~$(x,a,b,y)$ is an $M'$-augmenting path of length three. Its endpoints~$x,y$ were unmatched by~$M$, and its middle edge~$ab$ belongs to~$M'$.
If~$ab$ was added during the augmentation, then one of~$a,b$ was an unmatched endpoint of a path in~$\mathcal P$. This vertex is adjacent to~$x$ or~$y$, so the edge between them had two unmatched endpoints in~$M$, contradicting its maximality.
It remains to consider the case in which~$ab$ already belonged to~$M$. Then~$(x,a,b,y)$ was already an $M$-augmenting path.
Neither~$x$ nor~$y$ lies on a path in~$\mathcal P$, since both are still unmatched after the augmentation. If~$a$ or~$b$ lay on such a path, its middle edge would have been~$ab$, and the augmentation would have removed it.
Thus~$(x,a,b,y)$ is disjoint from every path in~$\mathcal P$ and could have been added to the family, contradicting its maximality.

To run this procedure on the double cover of~$J$, vertex~$v$ simulates both $v_{\mathrm L}$ and $v_{\mathrm R}$, using its identifier together with the side label to identify each copy. Across each physical edge~$uv$, it distinguishes messages for $u_{\mathrm L}v_{\mathrm R}$ and $v_{\mathrm L}u_{\mathrm R}$ by their side labels. The two simulated broadcasts can be sent in consecutive rounds.
\end{proof}

\Needspace{12\baselineskip}
\subsubsection{Completing the matching}\label{subsec:packing-iteration}

We now give the full procedure for computing a maximal fractional matching on a graph of bounded degree. \Cref{alg:bounded-degree-matching} starts with the input graph~$J_0$. Its successive phases compute matchings~$\widehat{M}_0,\widehat{M}_1,\widehat{M}_2,\ldots$ in the double covers of~$J_0,J_1,J_2,\ldots$, respectively. In each phase~$i$, the weights~$z_i$ determine which edges remain in~$J_{i+1}$, while~$y$ accumulates the contributions of all phases. A vertex with no remaining incident edge becomes inactive for the rest of the procedure.

\begin{algorithm}[H]
\caption{\textsc{BoundedDegreeFractionalMatching}}\label{alg:bounded-degree-matching}
\algrenewcommand\algorithmicindent{2em}
\algrenewcommand\algorithmicrequire{\textbf{Input}}
\algrenewcommand\algorithmicensure{\textbf{Output}}
\begin{algorithmic}
\Require Graph~$J_0$ with a fixed integer degree bound~$\Delta$.
\Ensure A maximal fractional matching~$y$ and the set~$F$ of edges given positive weight in the first phase.
\State Set~$y_e\gets 0$ for every edge of~$J_0$, and~$F\gets\varnothing$.
\For{$i=0,\ldots,\Delta-1$}
  \State Compute a maximal matching~$\widehat{M}_i$ by proposals in the double cover of~$J_i$.
  \If{$i=0$}
    \State Choose a maximal family of vertex-disjoint augmenting paths of length three.
    \State Augment~$\widehat{M}_0$ along all chosen paths (\Cref{lem:short-augmentations}).
    \State Set~$F\gets\{e\in E(J_0):\text{at least one copy of }e\text{ belongs to }\widehat{M}_0\}$.
  \EndIf
  \State Give each edge~$e$ of~$J_i$ weight~$z_i(e)$ equal to half the number of its copies in~$\widehat{M}_i$.
  \State Add~$2^{-i}z_i(e)$ to~$y_e$ for each edge~$e$ of~$J_i$.
  \State Form~$J_{i+1}$ from the edges~$uv$ of~$J_i$ with~$\ell_{z_i}(u)=\ell_{z_i}(v)=1/2$.
\EndFor
\State \Return $(y,F)$.
\end{algorithmic}
\end{algorithm}

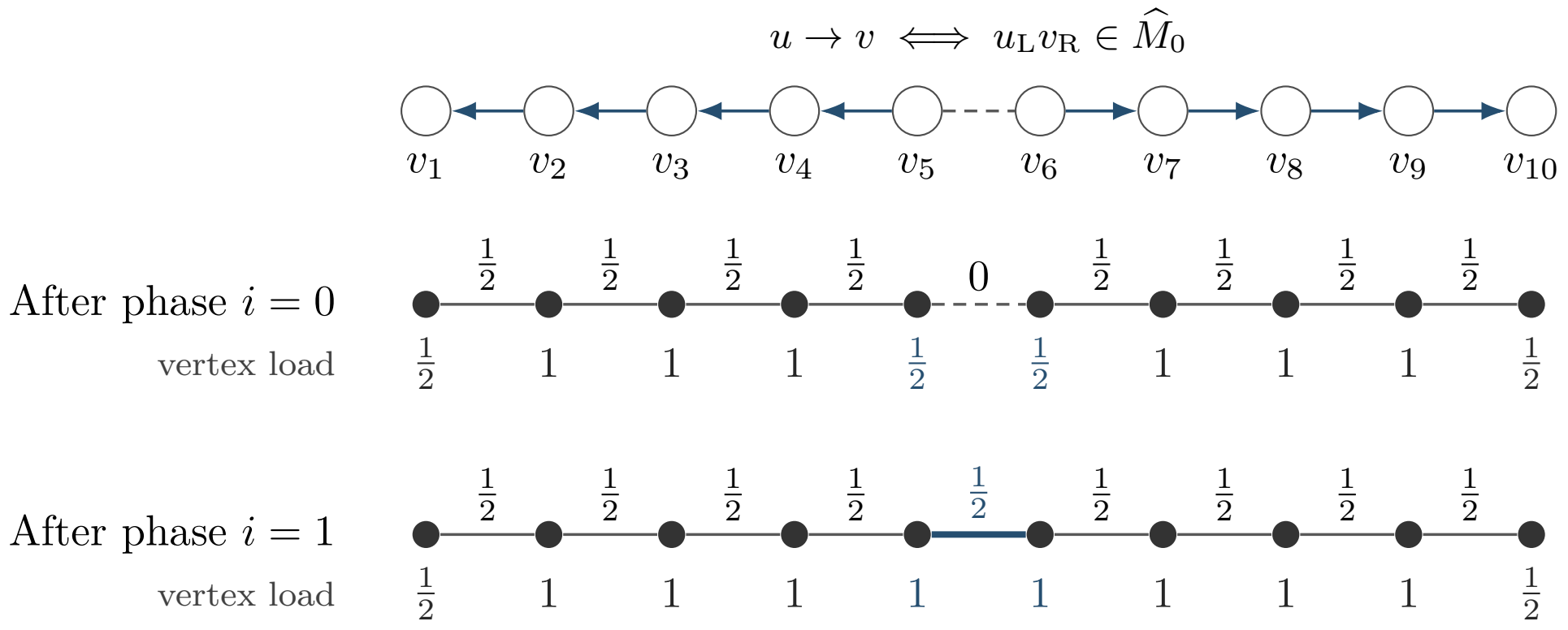
\begin{figure}[htbp]
\centering
\begin{tikzpicture}[x=1cm,y=1.5cm,
    copy vertex/.style={vertex,minimum size=4mm,inner sep=0pt},
    point/.style={circle,fill=black!80,minimum size=2.2mm,inner sep=0pt},
    weight/.style={above=2pt,font=\small,inner sep=1pt},
    row label/.style={anchor=east,font=\small},
    load value/.style={font=\small,text=black!85}]
  \node[anchor=south,font=\footnotesize] at (5.5,.23)
    {$u\to v \iff u_{\mathrm L}v_{\mathrm R}\in\widehat{M}_0$};
  \foreach \i in {1,...,10}
    \node[copy vertex,label={[font=\small,inner sep=1pt,yshift=-1mm]below:$v_{\i}$}] (m\i) at (\i,0) {};
  \foreach \i/\j in {5/4,4/3,3/2,2/1,6/7,7/8,8/9,9/10}
    \draw[arrow,ownerblue] (m\i) -- (m\j);
  \draw[edge,densely dashed] (m5) -- (m6);

  \foreach \row/\height/\title in {first/-1.05/{After phase $i=0$},final/-2.30/{After phase $i=1$}} {
    \node[row label] at (.40,\height) {\title};
    \node[row label,text=black!75,font=\scriptsize] at (.40,\height-.32) {vertex load};
    \foreach \i in {1,...,10}
      \node[point] (\row\i) at (\i,\height) {};
    \foreach \i/\j in {1/2,2/3,3/4,4/5,6/7,7/8,8/9,9/10}
      \draw[edge] (\row\i) -- node[weight] {$\tfrac12$} (\row\j);
    \foreach \i/\value in {1/{\tfrac12},2/1,3/1,4/1,7/1,8/1,9/1,10/{\tfrac12}}
      \node[load value] at (\i,\height-.32) {$\value$};
  }
  \draw[edge,densely dashed] (first5) -- node[weight] {$0$} (first6);
  \draw[support] (final5) -- node[weight,text=ownerblue] {$\tfrac12$} (final6);
  \foreach \i in {5,6} {
    \node[load value,text=ownerblue] at (\i,-1.37) {$\tfrac12$};
    \node[load value,text=ownerblue] at (\i,-2.62) {$1$};
  }
\end{tikzpicture}
\caption{Two matching phases on a path. Only~$v_5v_6$ enters the second phase.}
\label{fig:two-matching-phases}
\end{figure}

In \Cref{fig:two-matching-phases}, the middle edge~$v_5v_6$ has weight zero after the first phase, but each endpoint has load~$1/2$ from its other incident edge. Only~$v_5v_6$ passes to the second phase, which adds~$1/2$ to its weight and saturates both endpoints.

\FloatBarrier

We now show why at most~$\Delta$ phases suffice and why the accumulated weights form a maximal fractional matching.

\begin{lemma}\label{lem:packing}
For every fixed degree bound~$\Delta$, there is a deterministic procedure in the broadcast CONGEST model that, on any graph with edge set~$E$ and maximum degree at most~$\Delta$, computes a maximal fractional matching~$y=(y_e)_{e\in E}$. The number of rounds depends only on~$\Delta$.
Every unsaturated vertex with positive load in~$y$ has load at least~$1/2$, and all weights in~$y$ have denominator dividing~$2^\Delta$.
\end{lemma}

\begin{proof}
Consider \Cref{alg:bounded-degree-matching}. If~$J_0$ has no edges, the initial zero matching is maximal. Otherwise the double cover of~$J_0$ has a known bipartition and maximum degree at most~$\Delta$. \Cref{lem:short-augmentations} therefore gives the required first matching~$\widehat{M}_0$. It is maximal because it has no augmenting path of length one. In each later phase the proposal procedure from the same lemma gives a maximal matching directly. Thus \Cref{fact:double-cover-loads} applies to~$z_i$ in every phase.

A vertex~$v$ remains active in phase~$i+1$ only if it is incident to an edge of~$J_{i+1}$. We keep only edges whose two endpoints have load~$1/2$ in~$z_i$, so~$\ell_{z_i}(v)=1/2$. By \Cref{fact:double-cover-loads}, its unique incident edge of positive weight leads to a saturated neighbor. The saturated neighbor does not pass to the next phase, so~$v$ loses this edge. Every vertex that remains active therefore loses at least one incident edge. After at most~$\Delta$ phases no edges remain.
We combine the half-integral matchings from these phases by giving phase~$i$ weight~$2^{-i}$. Taking~$z_i$ to be zero outside~$J_i$ and in any unused phase, we obtain
\[
 y=\sum_{i=0}^{\Delta-1}2^{-i}z_i.
\]

\Needspace{6\baselineskip}
The weights~$y$ satisfy the capacity constraint at every vertex. Indeed, a vertex~$v$ that reaches phase~$i$ had load~$1/2$ in each earlier matching~$z_j$. Its accumulated load at the start of phase~$i$ is therefore
\[
 \sum_{j=0}^{i-1}2^{-j}\frac12=1-2^{-i}.
\]
This leaves capacity~$2^{-i}$ at~$v$. Phase~$i$ uses at most that much, and it uses the full amount if~$v$ has load one in~$z_i$. Thus the accumulated load never exceeds one, and a vertex saturated in~$z_i$ is also saturated in~$y$.

An edge whose endpoints are both unsaturated in~$z_i$ passes to the next phase, since \Cref{fact:double-cover-loads} gives load~$1/2$ at both endpoints. Thus an edge drops out only when one of its endpoints is saturated. Every edge of~$J_0$ eventually drops out, so each has a saturated endpoint in~$y$. This proves maximality. Since each~$z_i$ is half-integral and~$i\le\Delta-1$, every edge weight in~$y$ is a multiple of~$2^{-\Delta}$.

Now consider a vertex whose final load lies strictly between zero and one. Had its load in~$z_0$ been zero, all its neighbors would already have been saturated by \Cref{fact:double-cover-loads}. All its incident edges would have been discarded, and its load would have stayed zero. A load of one after the first phase would likewise have persisted. Its load in~$z_0$ was therefore~$1/2$, and subsequent phases can only add weight.

All remaining communication takes place in graphs of maximum degree at most the fixed number~$\Delta$.
A physical vertex simulates two virtual copies, so at most a constant factor more messages are needed.
Whenever the local description uses different messages on different edges, the vertex broadcasts the bounded list of messages together with their recipients' identifiers. Each receiver reads its own entry.
Identifiers have~$\mathcal O(\log n)$ bits, while port numbers, phase numbers, and packing numerators have a number of bits bounded in terms of~$\Delta$.
Thus every message has~$\mathcal O(\log n)$ bits, and the number of rounds depends only on~$\Delta$, as claimed.
\end{proof}

\Cref{step:matching} runs \textsc{BoundedDegreeFractionalMatching} on~$G[L]$ with~$\Delta=T-1$. For the exchanges in \Cref{step:exchanges}, it keeps the set~$F$ of edges with positive weight in~$z_0$. By \Cref{fact:double-cover-loads}, each vertex is incident to at most two edges of~$F$.

\FloatBarrier
\subsection{Initial cover and exchange candidates}\label{sec:candidates}

We start from the cover~$C_0=H\cup S$. To bound its size, we first ask which high-degree vertices can be matched to distinct zero-load neighbors. We group the vertices of~$H$ by how many such neighbors they have. Each vertex of~$H$ can make this count once the vertices in~$L$ have announced their load classes. Let
\[
 A=\{h\in H:|N_G(h)\cap U_0|\ge T/2\},\qquad B=H\setminus A.
\]
We use~$A$ to extend the fractional matching and obtain a lower bound on~$\tau(G)$.
The vertices of~$B$ are the leaders in \Cref{step:exchanges}. We count the exchange candidates available to them.

\subsubsection{Extending the fractional matching}

\begin{fact}\label{fact:initial-cover-size}
Let $C_0=H\cup S$ be the initial cover and let $y$ be the fractional matching on~$G[L]$.
Write $Y=\sum_e y_e$ for its total edge weight and $\lambda=\sum_{u\in U_+}\ell_y(u)$ for the total vertex load outside~$C_0$. Then
\[
 |C_0|=|H|+|S|=|H|+2Y-\lambda.
\]
\end{fact}
\begin{proof}
Summing the vertex loads counts each edge weight twice. Each vertex in~$S$ has load one, and the remaining vertices contribute~$\lambda$ in total. Thus $2Y=|S|+\lambda$. Since $H$ and $S$ are disjoint, $|C_0|=|H|+|S|=|H|+2Y-\lambda$.
\end{proof}

\begin{lemma}\label{lem:base-bound}
The initial cover~$C_0=H\cup S$ satisfies
\[
 |C_0|\le2\tau(G)+|B|-|A|-\lambda,
 \qquad |U_+|\le2\lambda.
\]
\end{lemma}
\begin{proof}
Fix $X\subseteq A$. By the definition of~$A$, each vertex of~$X$ has at least~$T/2$ neighbors in~$U_0$. Counting the edges to these neighbors at their endpoints in~$X$ counts each edge exactly once, giving at least~$(T/2)|X|$ edges between~$X$ and~$N_G(X)\cap U_0$.
The density bound therefore gives
\[
 \frac T2|X|
 \le a\bigl(|X|+|N_G(X)\cap U_0|\bigr),
\]
and hence
\[
 |N_G(X)\cap U_0|
 \ge\left(\frac{T}{2a}-1\right)|X|
 \ge |X|.
\]
The last inequality uses~$T\ge4a$. By Hall's theorem, we can match each vertex of~$A$ to a distinct neighbor in~$U_0$.
We use this matching only in the proof, to extend~$y$ from~$G[L]$ to~$G$. Keep the weights of~$y$ on~$G[L]$ and initially give all other edges of~$G$ weight zero. Each new matching edge joins a vertex of~$A\subseteq H$ to a vertex of~$U_0$, so both endpoints have load zero. Giving each matching edge weight one raises the load at its endpoints to exactly one, since the matching edges are pairwise disjoint. The resulting fractional matching of~$G$ has total weight~$Y+|A|$, since we have added one edge of weight one for each vertex of~$A$.

To bound the weight of the extended matching, let $w$ be any fractional matching of~$G$ and~$x$ any fractional vertex cover. Then
\[
 \sum_{uv\in E(G)}w_{uv}
 \overset{(1)}{\le}
 \sum_{uv\in E(G)}w_{uv}(x_u+x_v)
 \overset{(2)}{=}
 \sum_v x_v\ell_w(v)
 \overset{(3)}{\le}
 \sum_v x_v.
\]
For each edge~$uv$, the cover constraint gives $1\le x_u+x_v$. Multiplying both sides by $w_{uv}\ge 0$ gives $w_{uv}\le w_{uv}(x_u+x_v)$, and summing over all edges yields~(1). Collecting the terms at each vertex~$v$ gives~(2), with coefficient~$\ell_w(v)$ at~$x_v$. This load is at most one, so $x_v\ell_w(v)\le x_v$ for each~$v$, giving~(3).

Applying the inequality above to the extended matching gives $Y+|A|\le\sum_v x_v$ for every fractional vertex cover~$x$. Minimizing over all such covers gives $Y+|A|\le\tau(G)$. \Cref{fact:initial-cover-size} therefore yields
\[
 |C_0|\le |H|+2(\tau(G)-|A|)-\lambda
       =2\tau(G)+|B|-|A|-\lambda,
\]
where the equality uses $|H|=|A|+|B|$. For the second bound, each vertex of~$U_+$ contributes at least~$1/2$ to~$\lambda$ by \Cref{lem:packing}, so $|U_+|\le 2\lambda$.
\end{proof}

\Needspace{11\baselineskip}
\subsubsection{Exchange clusters}

If $|A|+\lambda\ge |B|$, \Cref{lem:base-bound} already gives $|C_0|\le2\tau(G)$. Otherwise, the same bound shows that saving $|B|$ vertices suffices. We distinguish these cases only in the proof. In both cases the algorithm looks for removals near the leaders in~$B$. Let $S_B\coloneqq S\cap N_G(B)$ be the set of their saturated neighbors.

An \emph{exchange cluster}~$Q$ consists of one or two vertices of~$S$. If we choose~$Q$ for an exchange, we remove one vertex of~$Q$, its \emph{representative}~$r_Q$, and add the neighbors of~$r_Q$ outside~$C_0$.

Our exchanges leave every vertex of~$U_0$ outside the cover, so any neighbor of such a vertex must stay in the cover. We therefore partition~$S_B$ into the sets
\[
 S_0\coloneqq\{s\in S_B:N_G(s)\cap U_0=\varnothing\},\qquad S_1\coloneqq S_B\setminus S_0.
\]

\begin{lemma}\label{lem:clusters}
There exists a deterministic algorithm in the broadcast CONGEST model that constructs a family~$\mathcal Q$ of pairwise disjoint exchange clusters satisfying
\[
 |\mathcal Q|\ge\frac{|S_B|-2|U_+|}{3}.
\]
Each cluster~$Q$ is connected and contains a vertex adjacent to a leader in~$B$. Its representative~$r_Q$ has no neighbor in~$U_0$. Each member of~$Q$ knows its cluster and its representative. Every cluster vertex has degree less than~$T$ in~$G$. The algorithm requires a constant number of rounds.
\end{lemma}

\begin{figure}[H]
\centering
\begin{tikzpicture}[
  x=.91cm,y=1.05cm,
  vertex/.append style={minimum size=5mm},
  owner/.append style={minimum size=6mm},
  every label/.style={font=\small},
  chosen/.style={support,line width=1.8pt},
  weight/.style={above=4.5pt,font=\small,text=black,inner sep=0pt}
]
\node[owner,label=below:{$h\in B$}] (h) at (0,0) {};
\node[representative,label=below:$q$] (q) at (2.8,2.05) {};
\node[selected,label=below:$s_1$] (s1) at (2.8,.45) {};
\node[selected,label=below:$s_2$] (s2) at (2.8,-1.45) {};
\node[selected,label=below:$t$] (t) at (8,2.05) {};
\node[representative,label=below:$r_1$] (r1) at (8,.45) {};
\node[representative,label=below:$r_2$] (r2) at (8,-1.45) {};
\node[free,label=above:{$u_1\in U_0$}] (u1) at (5.25,1.2) {};
\node[free,label=below:{$u_2\in U_0$}] (u2) at (5.25,-2.38) {};
\draw[edge] (h)--(q) (h)--(s1) (h)--(s2);
\draw[edge] (s1)--node[weight,pos=.55] {$0$} (u1)
            (s2)--node[weight,pos=.74] {$0$} (u2);
\draw[support,dashed] (q)--node[weight,pos=.64] {$1$} (t)
                      (s1)--node[weight,pos=.74] {$\frac{1}{2}$} (r2);
\draw[support,dashed,preaction={draw=white,solid,line width=4.5pt,shorten <=2pt,shorten >=2pt}]
  (s2)--(r1);
\path (s2)--node[weight,pos=.24] {$\frac{1}{2}$} (r1);
\draw[chosen] (s1)--node[weight,pos=.76] {$\frac{1}{2}$} (r1)
              (s2)--node[weight,pos=.50] {$\frac{1}{2}$} (r2);
\draw[support,dashed] (-2.5,-3.55)--(-1.75,-3.55) node[right,black,font=\small]{other edge of~$F$};
\draw[chosen] (1.55,-3.55)--(2.30,-3.55) node[right,black,font=\small]{matching edge in~$F$};
\node[representative,minimum size=4mm] at (6.6,-3.55) {};
\node[right,font=\small] at (6.85,-3.55) {representative};
\end{tikzpicture}
\caption{Three exchange clusters near~$h$. Edge labels give the first-phase weights~$z_0$. The two bold edges show which vertices are paired to form clusters.}
\label{fig:cluster-example}
\end{figure}
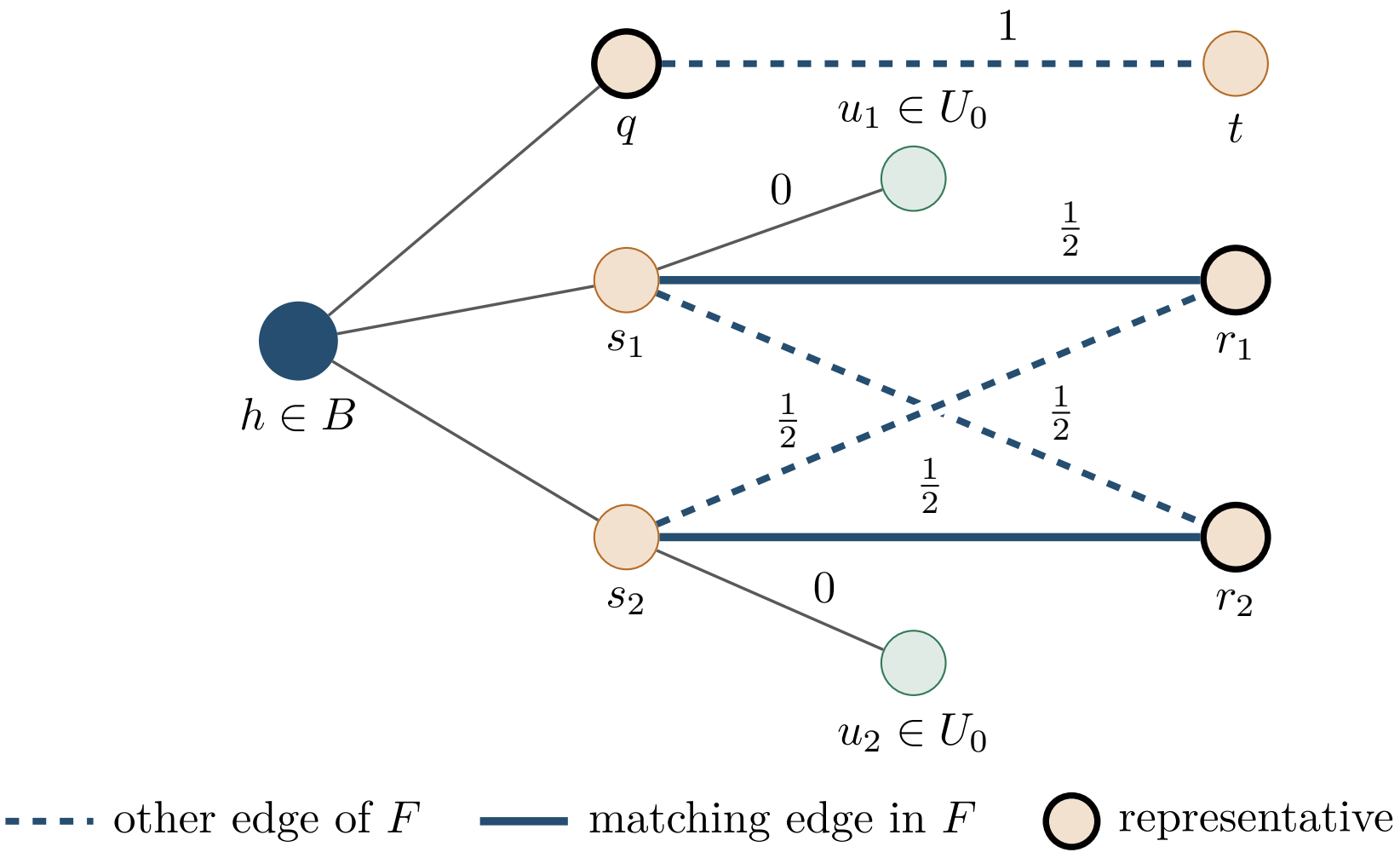

Each $s\in S_0$ forms the cluster~$\{s\}$ and is its representative. In \Cref{fig:cluster-example}, $q$ represents~$\{q\}$, and its neighbors $h$ and~$t$ lie outside this cluster. For $s\in S_1$, a neighbor $u\in U_0$ stays outside the cover, so $s$ must cover $su$ (see $s_1u_1$ in \Cref{fig:cluster-example}). Since~$s$ must stay, we look for a neighbor~$r$ that can represent the pair~$\{s,r\}$. For this search we use the edges of~$F$, which received positive weight in the first phase. The matching used to assign these weights has no augmenting path of length three (\Cref{subsec:short-augmentations}). We use this property to show that every neighbor~$r$ reached along such an edge has no neighbor in~$U_0$.

\Needspace{9\baselineskip}
\begin{fact}\label{fact:support-neighbors}
For every $s\in S_1$, at least one edge of~$F$ is incident to~$s$. For every such edge~$sr$, the vertex~$r$ has no neighbor in~$U_0$.
\end{fact}
\begin{proof}
Choose a neighbor $u\in U_0$ of~$s$. Since $u$ has final load zero, it also had load zero in the first phase, so both its copies were unmatched in~$\widehat{M}_0$. Each copy of~$s$ is adjacent to an unmatched copy of~$u$. By maximality, both copies of~$s$ were matched, so at least one edge of~$F$ is incident to~$s$.

For any such edge~$sr$, interchange the sides of the double cover if necessary so that $s_{\mathrm L}r_{\mathrm R}\in\widehat{M}_0$. If $r$ had a neighbor $w\in U_0$, the double cover would contain the path
\[
 u_{\mathrm R} - \mathord{\underbrace{s_{\mathrm L} - r_{\mathrm R}}_{\text{matched}}} - w_{\mathrm L}.
\]
Both endpoints are unmatched because $u,w\in U_0$, and they are distinct copies even if $u=w$. This would be an augmenting path of length three, which \Cref{lem:short-augmentations} excludes in the first phase.
\end{proof}

We can now form the pairs in \Cref{lem:clusters}. \Cref{fact:support-neighbors} ensures that a neighbor reached along an edge of~$F$ from~$S_1$ has no neighbor in~$U_0$. To use it as a representative, we still need it to lie in the cover and to belong to only one cluster.

\begin{proof}[Proof of \Cref{lem:clusters}]
A vertex of~$U_+$ cannot represent a pair because it lies outside the initial cover~$C_0$, and each vertex of~$S_0$ already represents its own cluster. We keep the vertices of~$S_1$ whose neighbors along edges of~$F$ avoid both sets and write
\[
 S_1' \coloneqq \{s\in S_1 : \forall v\in U_+\cup S_0,\; sv\notin F\}.
\]

Consider the edges $sr\in F$ with $s\in S_1'$. By \Cref{fact:support-neighbors}, each such $s$ has at least one incident edge in~$F$, and every such $r$ has no neighbor in~$U_0$. The positive weight of~$sr$ in~$z_0$ gives~$r$ positive final load, since edge weights never decrease. As $r\notin U_+$, this puts $r$ in~$S$. These edges form a bipartite graph because every $s\in S_1'$ has a neighbor in~$U_0$ and every $r$ has none.

We choose a matching so that no vertex belongs to two pairs. Each matched edge $sr$ gives a pair $\{s,r\}$ represented by~$r$. For the lower bound on the number of pairs, we need even an unmatched $s\in S_1'$ to have a neighbor representing a pair. We therefore choose the matching to be maximal. If a neighbor of an unmatched~$s$ were also unmatched, we could add the edge joining them. In \Cref{fig:cluster-example}, for example, the matching uses $s_1r_1$ and $s_2r_2$ among the four edges of weight~$1/2$ in~$z_0$. These pairs together with the one-vertex clusters from~$S_0$ form~$\mathcal Q$.

Neither endpoint of a matched edge belongs to~$S_0$, so the pairs are also disjoint from the one-vertex clusters. Each cluster contains a vertex of~$S_B$ adjacent to a leader, and all its vertices lie in~$S\subseteq L$ and have degree less than~$T$. After the vertices announce their load classes and the leaders announce their membership in~$B$, each saturated vertex knows whether it belongs to~$S_0$ or~$S_1$. Announcing these classes lets each vertex of~$S_1$ test membership in~$S_1'$ and tell its neighbors the result. The vertices of~$S_1'$ propose along their incident edges of~$F$ using the proposal procedure from \Cref{lem:short-augmentations}. Each vertex is incident to at most two such edges by \Cref{fact:double-cover-loads}, so this takes a constant number of rounds.

To count the clusters, we show that each $s\in S_1$ has a neighbor along an edge of~$F$ either in~$U_+$ or among the representatives. If $s\notin S_1'$, it has such a neighbor in~$U_+\cup S_0$, and each $v\in S_0$ represents~$\{v\}$. If $s\in S_1'$, it is adjacent either to the representative of its own pair or, by maximality, to that of another pair.

Each vertex of~$U_+$ and each representative is incident to at most two edges of~$F$. Since there is one representative per cluster, $|S_1|\le 2(|U_+|+|\mathcal Q|)$. Each vertex of~$S_0$ gives a distinct cluster, so $|S_0|\le|\mathcal Q|$ and hence
\[
 |S_B|=|S_0|+|S_1|\le 3|\mathcal Q|+2|U_+|,
\]
as claimed.
\end{proof}

\FloatBarrier
\Needspace{8\baselineskip}
\subsection{Choosing the exchanges}\label{sec:exchange}

\Cref{lem:clusters} gives disjoint clusters, each with one representative. Two adjacent representatives cannot both leave the cover, since their common edge would be uncovered. If we remove an independent set~$R$ of representatives, we must add their distinct neighbors outside~$C_0$, all of which lie in~$U_+$. The saving is therefore $|R|-|N_G(R)\cap U_+|$. We show how the leaders can guarantee a positive saving when sufficiently many clusters are available.

\begin{lemma}\label{lem:exchange}
Let~$G\in\mathcal C_a$. Let~$C_0$ be a vertex cover of~$G$, let~$B\subseteq C_0$, and let~$V(G)\setminus C_0=U_0\mathbin{\dot\cup}U_+$.
Suppose that~$\mathcal Q$ is a family of pairwise disjoint connected sets in~$C_0\setminus B$, each containing at most two vertices and each having a neighbor in~$B$.
For every~$Q\in\mathcal Q$, let~$r_Q\in Q$ be a representative with no neighbor in~$U_0$.
Assume that every vertex in~$\bigcup\mathcal Q$ has degree at most a fixed constant~$T$, and that the sets, clusters, and representatives are known locally.

Then a deterministic constant-round broadcast CONGEST algorithm finds a set~$R$ of representatives such that
\[
 C'=(C_0\setminus R)\cup\bigl(N_G(R)\cap U_+\bigr)
\]
is a vertex cover, and for some constants~$\kappa,C_a>0$ depending only on~$a$ its saving~$g=|C_0|-|C'|$ satisfies
\begin{equation}\label{eq:exchange-gain}
 g\ge0,\qquad g\ge\kappa|\mathcal Q|-C_a|B|-a\bigl(|B|+|U_+|\bigr).
\end{equation}
The number of rounds depends only on~$a$ and~$T$.
\end{lemma}

To prove \Cref{lem:exchange}, we bound the two terms in the saving separately. First we keep enough candidates that leaders can choose removals independently. We then encode each choice in a short broadcast. Finally we count the neighbors that must be added and subtract this cost from the number removed.

\subsubsection{Assigning candidates to leaders}

\begin{figure}[htbp]
\centering
\begin{tikzpicture}[x=1cm,y=1cm]
\node[owner,label=left:$h\in B$] (h) at (0,0) {};
\node[selected,label=below:$s$] (s) at (2,0) {};
\node[representative,label=below:$r_Q$] (r) at (4,0) {};
\node[free,label=above:$u_0$] (u0) at (2,1.25) {};
\node[free,label=above:$u_+$] (up) at (4,1.25) {};
\draw[edge] (h)--(s) (s)--(u0) (r)--(up);
\draw[support] (s)--(r);
\begin{scope}[on background layer]
\draw[ownerblue!60,dashed,rounded corners] (1.48,-.84) rectangle (4.55,.48);
\end{scope}
\node[below,font=\small] at (3,-.84) {cluster~$Q$};
\draw[arrow] (5.2,0)--(6.2,0);
\node[owner,label=below:$h$] (hh) at (7,0) {};
\node[selected,label=below:$Q$] (q) at (9,0) {};
\draw[edge] (hh)--(q);

\end{tikzpicture}
\caption{A cluster in~$G$ (left) and its vertex in the minor~$J$ (right).}
\label{fig:candidate-pair}
\end{figure}
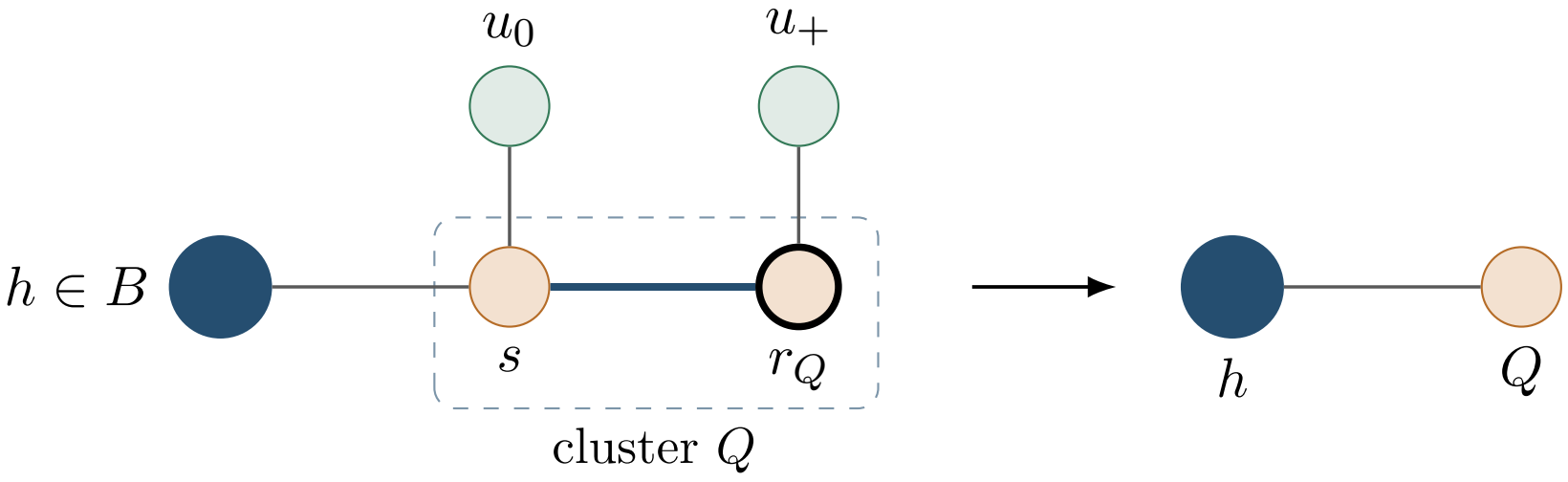

Contract each~$Q\in\mathcal Q$ to one vertex, keep the leaders in~$B$, and delete the other vertices. Write~$J$ for the resulting simple minor of~$G$ and~$X$ for its candidate vertices. We use the same symbol~$Q$ for a cluster in~$G$ and its single vertex in~$X$. Selecting~$Q$ in~$J$ means removing only its representative~$r_Q$ from the cover in~$G$. The identifier of~$Q$ is the identifier of~$r_Q$. If two representatives are adjacent in~$G$, their clusters are adjacent in~$J$. Thus an independent set of candidates in~$J$ gives an independent set of representatives in~$G$.
Each cluster simulates its vertex of~$J$ by exchanging lists of neighboring cluster and leader identifiers across its internal edge, if it has one, and discarding duplicates. Each list has bounded length because both cluster vertices have degree at most~$T$. In \Cref{fig:candidate-pair}, the edge $hs$ makes the leader~$h$ adjacent to~$Q$ after $sr_Q$ is contracted. If we select~$Q$ for an exchange, we remove~$r_Q$, while~$s$ stays to cover the edge~$su_0$.

\FloatBarrier

We want different leaders to choose removals independently. We assign each candidate we keep to an adjacent leader, its \emph{owner}, so that adjacent candidates in this set have the same owner. Then representatives chosen by different owners cannot be adjacent. The local rule first keeps candidates with at most $D=\lceil4a\rceil$ candidate neighbors. These candidates choose owners and compare owner identifiers. The next lemma bounds how many candidates survive both tests.

\Needspace{9\baselineskip}
\begin{lemma}\label{lem:eligible}
There are positive constants~$W,\beta$ depending only on~$a$, a set~$E\subseteq X$, and a choice of owner~$o(v)\in B\cap N_J(v)$ for every~$v\in E$ such that
\[
 |E|\ge\frac{|X|}{2W}-\beta|B|.
\]
Every vertex of~$E$ has at most~$D$ neighbors in~$E$, and adjacent vertices of~$E$ have the same owner.
The set~$E$ and its owner labels can be computed in a constant number of broadcast rounds.
\end{lemma}

\begin{proof}
Keep the candidates with at most~$D$ candidate neighbors. Write
\[
 X_0=\{v\in X:\deg_{J[X]}(v)\le D\}.
\]
The density bound on~$J[X]$ gives a degree sum of at most~$2a|X|$. Each candidate in~$X\setminus X_0$ contributes more than $D\ge4a$ to this sum, so at most half the vertices are excluded.

Each vertex~$v\in X_0$ chooses its neighbor in~$B$ with the smallest identifier as its owner~$o(v)$.
Call~$v$ eligible if no neighbor of~$v$ in~$X_0$ has an owner with a smaller identifier, and let~$E$ be the set of eligible vertices.
If two eligible vertices are adjacent and have different owners, the vertex with the larger owner identifier would not be eligible.
Thus adjacent eligible vertices have the same owner, as required.

It remains to show that enough candidates are eligible. For this count, we direct an edge from every vertex of~$X_0\setminus E$ towards one neighbor whose owner has a smaller identifier.
Owner identifiers strictly decrease along every directed walk, so such a walk eventually reaches~$E$.
To apply the minor-density bound, choose $r=\lfloor a\rfloor+1$, the smallest integer greater than~$a$. Take a maximal family~$\mathcal P$ of vertex-disjoint directed paths with exactly~$r$ vertices.
Owner identifiers decrease along each path, so its~$r$ vertices have distinct owners. In \Cref{fig:owner-paths}, contracting the path $v_1v_2v_3v_4$ gives a vertex adjacent to all four leaders $h_1,\ldots,h_4$.
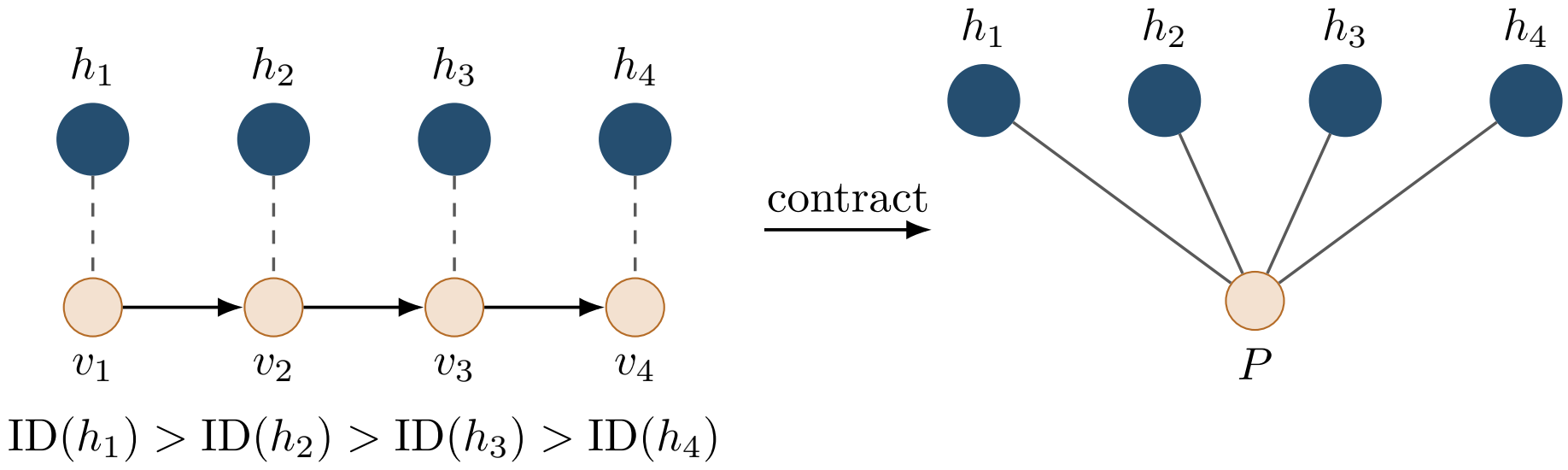
\begin{figure}[htbp]
\centering
\begin{tikzpicture}[x=1cm,y=1cm,font=\small,
  vertex/.append style={minimum size=4.5mm},
  owner/.append style={minimum size=5.5mm}]
\foreach \j/\xx in {1/0,2/1.4,3/2.8,4/4.2}{
 \node[owner,label=above:$h_{\j}$] (h\j) at (\xx,1.3) {};
 \node[selected,label=below:$v_{\j}$] (v\j) at (\xx,0) {};
 \draw[edge,dashed] (h\j)--(v\j);
}
\draw[arrow] (v1)--(v2);
\draw[arrow] (v2)--(v3);
\draw[arrow] (v3)--(v4);
\node at (2.1,-1.02) {$\operatorname{ID}(h_1)>\operatorname{ID}(h_2)>\operatorname{ID}(h_3)>\operatorname{ID}(h_4)$};
\draw[arrow] (5.2,.6)--node[above]{contract}(6.5,.6);
\node[selected,label=below:$P$] (p) at (9,.05) {};
\foreach \j/\xx in {1/6.9,2/8.3,3/9.7,4/11.1}{
 \node[owner,label=above:$h_{\j}$] (hh\j) at (\xx,1.6) {};
 \draw[edge] (hh\j)--(p);
}

\end{tikzpicture}
\caption{Contracting a path of four candidates gives a vertex adjacent to their four distinct owners.}
\label{fig:owner-paths}
\end{figure}

Delete the candidates outside the chosen paths and contract each path to one vertex. Keep all leaders in~$B$ and only the edges joining a contracted path to the owners of its vertices.
The resulting minor has~$|B|+|\mathcal P|$ vertices and at least~$r|\mathcal P|$ edges, so
\[
 r|\mathcal P|\le a\bigl(|B|+|\mathcal P|\bigr),
 \qquad
 |\mathcal P|\le\frac{a}{r-a}|B|.
\]

Every vertex of~$X_0$ lies at distance at most~$r-1$ in~$J[X_0]$ from an eligible vertex or from a path in~$\mathcal P$.
Indeed, either its directed walk reaches~$E$ within this distance, or the first~$r$ vertices form a path that meets~$\mathcal P$, by maximality.
The eligible vertices and the vertices on the chosen paths give at most $|E|+r|\mathcal P|$ centers for these balls. From any center, at most~$D^j$ vertices can be reached in exactly~$j$ steps. Put $W=\sum_{j=0}^{r-1}D^j$, an upper bound on the number of vertices in one ball of radius~$r-1$. Thus
\[
 |X_0|\le W\bigl(|E|+r|\mathcal P|\bigr).
\]
Combining the two bounds and using~$|X_0|\ge |X|/2$ gives
\[
 |E|\ge\frac{|X|}{2W}-\frac{ra}{r-a}|B|.
\]

This gives the stated bound with $\beta=ra/(r-a)$. Only~$D$ enters the distributed algorithm. The candidates count candidate neighbors, choose an owner, and compare owner identifiers with those of adjacent candidates.
All these steps use a constant number of short broadcasts.
\end{proof}

\FloatBarrier
\subsubsection{Encoding an independent set}

By \Cref{lem:eligible}, no edge joins eligible candidates with different owners. We can therefore choose an independent set separately for each leader~$h\in B$. Write~$E_h=\{v\in E:o(v)=h\}$ for its candidates. To choose an independent set in~$J[E_h]$, the leader needs to know which candidates are adjacent and what it would cost to remove their representatives.
Each eligible cluster reports its identifier, its owner's identifier, the identifiers of its at most~$D$ eligible neighbors, and those of its representative's neighbors in~$U_+$. In a two-vertex cluster the members first exchange their information, so either member adjacent to~$h$ can send the complete report. Each leader reads the reports addressed to it and counts each cluster once. Since each cluster vertex has degree at most~$T$, this takes a constant number of broadcasts even when~$h$ receives reports from many clusters at once.

From these reports the owner can evaluate an exchange locally. It must still communicate its choice in a single short broadcast. We therefore consider independent sets described by a triple of integers, called a seed, from which each candidate can recover its own decision. For a nonempty group we use the standard pairwise independent family of affine maps modulo a prime~\cite[Section~2.1]{LubyWigderson}.

Choose the smallest prime~$q$ larger than every identifier in~$E_h$ and at least~$4(D+1)$, and put~$s=\lfloor q/(2(D+1))\rfloor$.
By Bertrand's postulate, $q$ has~$\mathcal O(\log n)$ bits.
For two numbers~$\alpha,z\in\mathbb F_q$, mark~$v\in E_h$ when
\[
 (\alpha\operatorname{ID}(v)+z)\bmod q<s,
\]
and keep a marked vertex only if none of its neighbors in~$E_h$ is marked.
Each candidate can apply this test to its own identifier and the identifiers of its eligible neighbors using the seed broadcast by their common owner. The resulting set~$I_{\alpha,z}$ is independent for every choice of the seed~$(q,\alpha,z)$.

For example, let $D=4$ and suppose one owner has candidates with identifiers $1,2,7$, with a single edge joining $1$ and~$2$. Then $q=23$ and $s=2$, so residues $0$ and~$1$ are marked. With $(\alpha,z)=(1,22)$ the residues are $0,1,6$. Both marked candidates have a marked neighbor, so neither is kept. With $(\alpha,z)=(4,19)$ the residues are $0,4,1$. This time the marked candidates~$1$ and~$7$ are nonadjacent, so both are kept.

To bound the saving, we first show that some seed selects a fixed fraction of~$E_h$. We then bound how many neighbors the owner would have to add for that choice.

\begin{fact}\label{fact:seed-size}
For some $\alpha,z\in\mathbb F_q$, the independent set $I_{\alpha,z}$ contains at least $\eta|E_h|$ vertices, where $\eta=1/(8(D+1))$.
\end{fact}
\begin{proof}
To prove existence, choose~$\alpha$ and~$z$ independently and uniformly from~$\mathbb F_q$.
Every vertex is marked with probability~$p=s/q$, and the marks on any two distinct vertices are independent.
Indeed, for any prescribed pair of hash values, the two affine equations have a unique solution for~$\alpha,z$ because the identifiers are distinct modulo~$q$.
Since $s=\lfloor q/(2(D+1))\rfloor$ and $q\ge4(D+1)$, rounding down reduces the marking probability by at most $1/q\le 1/(4(D+1))$. Thus
\[
 \frac1{4(D+1)}\le p\le\frac1{2(D+1)}.
\]
By pairwise independence, a vertex~$v$ and any one of its neighbors are both marked with probability~$p^2$. Summing over its neighbors bounds the probability of at least one such conflict by~$\deg_{J[E_h]}(v)p^2$.
A marked vertex is kept unless such a conflict occurs. Since its degree is at most~$D$ and $Dp\le1/2$, the conflict probability is at most $Dp^2\le p/2$. Subtracting this from the probability of a mark gives
\[
 \Pr(v\in I_{\alpha,z})\ge p-Dp^2\ge p/2\ge \frac{1}{8(D+1)}=\eta,
\]
where the last inequality uses the lower bound on~$p$. Summing over the vertices of~$E_h$ gives $\mathbb E|I_{\alpha,z}|\ge\eta|E_h|$. At least one seed therefore selects at least~$\eta|E_h|$ vertices.
\end{proof}

\subsubsection{Exchange savings}

\begin{proof}[Proof of \Cref{lem:exchange}]
For an independent set~$I\subseteq E_h$, define its profit by
\[
 p_h(I)=|I|-
 \left|N_G\bigl(\{r_Q:Q\in I\}\bigr)\cap U_+\right|.
\]
Thus the first term counts representatives that can leave the cover, and the second term counts the vertices that this owner may have to add.
The owner knows the neighbors in~$U_+$ of each of its representatives, so it can evaluate the profit of any proposed set by counting their distinct neighbors. It enumerates the empty set and all sets described by its seeds in a fixed order and chooses the first set~$I_h$ of maximum profit.
Since the empty set is available, the profit~$p_h(I_h)$ is nonnegative.

Return to the candidates with identifiers $1,2,7$. Suppose that the representatives of $1$ and~$2$ each have two neighbors in~$U_+$ and the representative of~$7$ has none. The seed $(4,19)$ selects $1$ and~$7$, with profit $2-2=0$. The seed $(1,16)$ gives residues $17,18,0$ and selects only~$7$, with profit $1-0=1$. Any set containing $1$ or~$2$ adds at least two vertices and removes at most two, since $1$ and~$2$ are adjacent. The owner therefore chooses the singleton~$\{7\}$.

We can now check the last panel of \Cref{fig:subdivided-star}. The center~$h$ owns all~$k$ singleton clusters~$\{u_i\}$. No two middle vertices are adjacent, and all their neighbors are already in~$C_0$. The seed $(\alpha,z)=(0,0)$ marks every candidate and hence selects all~$k$ for removal. Removing them gives profit~$k$, the largest possible. The cover now consists of the center and the~$k$ leaves, so its size drops from~$2k+1$ to~$k+1$.

To bound the cost of any choice by an owner~$h$, let
\[
 U_h=N_G\bigl(\{r_Q:Q\in E_h\}\bigr)\cap U_+.
\]
For $E_h\ne\varnothing$, \Cref{fact:seed-size} gives a seed that selects at least~$\eta|E_h|$ candidates. Its cost is at most~$|U_h|$, since every vertex it adds lies in~$U_h$. The maximum profit is at least the profit of this seed. If $E_h=\varnothing$, the profit and cost are both zero. Thus in either case
\[
 p_h(I_h)\ge\eta|E_h|-|U_h|.
\]

A vertex of~$U_+$ may belong to several sets~$U_h$. We count each such membership as one edge of a minor.
For each owner~$h$, contract the connected set consisting of~$h$ and all eligible clusters assigned to it.
These sets are disjoint, because every cluster has only one owner, and none contains a vertex of~$U_+$.
Delete all vertices except the contracted leaders and the vertices of~$U_+$, and keep exactly the edges~$hu$ with~$u\in U_h$.
Each such edge is present after contraction, since a representative in the branch set of~$h$ is adjacent to~$u$.
The resulting minor gives
\[
 \sum_{h\in B}|U_h|\le a\bigl(|B|+|U_+|\bigr).
\]

The clusters chosen by the owners in~$J$ determine which vertices leave the cover in~$G$. We remove the set of representatives~$R=\{r_Q:h\in B,\ Q\in I_h\}$. The other vertex of each chosen pair stays in the cover.
The chosen clusters are independent within each owner group, and eligible clusters of different owners have no edge between them, so~$R$ is independent in~$G$.
Every neighbor of~$R$ outside~$C_0$ lies in~$U_+$, because the representatives have no neighbor in~$U_0$.
Removing~$R$ and adding~$N_G(R)\cap U_+$ therefore gives a vertex cover.

Each representative is removed once. Different owners, however, can count the same added vertex in their local costs. In \Cref{fig:profit}, both owners count~$u$, so their local profits sum to two. The exchange removes four representatives and adds~$u$ once, saving three vertices.

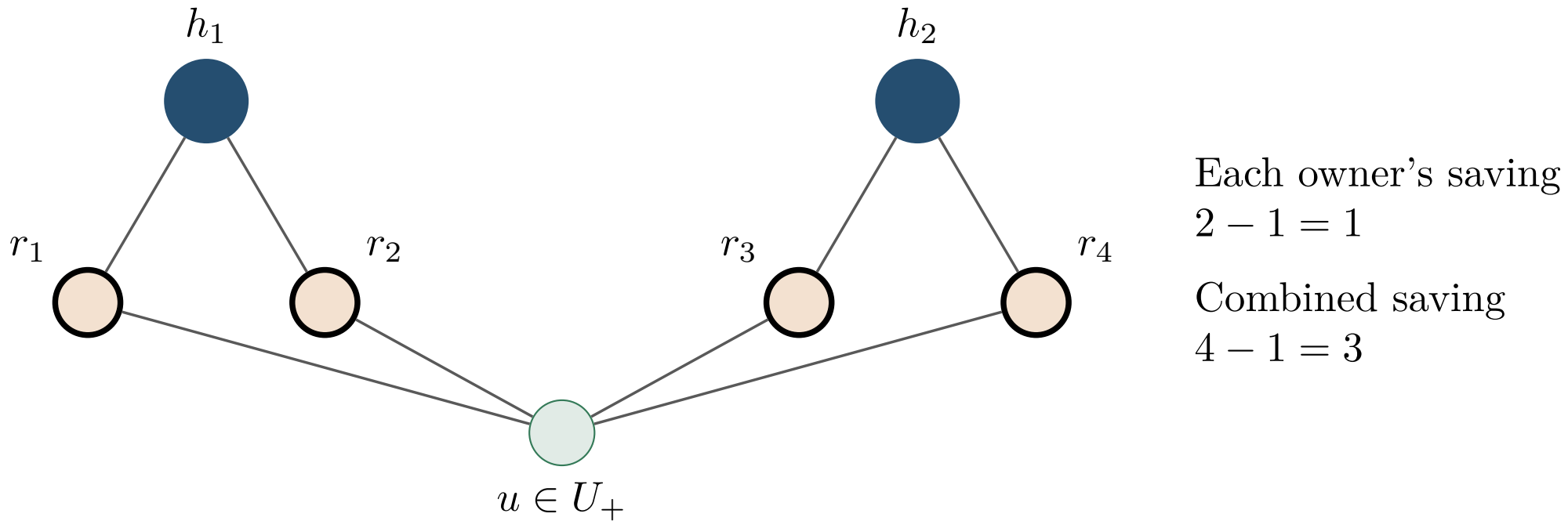
\begin{figure}[H]
\centering
\begin{tikzpicture}[x=1cm,y=1cm,font=\small]
\node[owner,label=above:$h_1$] (h1) at (1,1.7) {};
\node[owner,label=above:$h_2$] (h2) at (7,1.7) {};
\node[representative,label=above left:$r_1$] (r1) at (0,0) {};
\node[representative,label=above right:$r_2$] (r2) at (2,0) {};
\node[representative,label=above left:$r_3$] (r3) at (6,0) {};
\node[representative,label=above right:$r_4$] (r4) at (8,0) {};
\node[free,label=below:$u\in U_+$] (u) at (4,-1.1) {};
\draw[edge] (h1)--(r1) (h1)--(r2) (h2)--(r3) (h2)--(r4);
\foreach \j in {1,2,3,4}{\draw[edge] (r\j)--(u);}
\node[align=left,anchor=west] at (9.2,.35) {Each owner's saving\\$2-1=1$\\[6pt]Combined saving\\$4-1=3$};
\end{tikzpicture}
\caption{Two owners share one added vertex~$u$. Each owner counts~$u$ in its own cost, but the combined exchange adds~$u$ only once.}
\label{fig:profit}
\end{figure}

Since the sum of the local profits counts a shared neighbor once for each owner that adds it, this sum is a lower bound on the global saving. We obtain
\begin{align*}
 g
 &\overset{(1)}{\ge}\sum_{h\in B}p_h(I_h)\\
 &\overset{(2)}{\ge}\eta|E|-\sum_{h\in B}|U_h|\\
 &\overset{(3)}{\ge}\frac{\eta}{2W}|\mathcal Q|-\eta\beta|B|
       -a\bigl(|B|+|U_+|\bigr).
\end{align*}
In (1) each shared neighbor is added only once to the final cover. For (2), sum the profit bounds for the owners and use that their sets~$E_h$ partition~$E$. For (3), apply \Cref{lem:eligible} to~$|E|$ with $|X|=|\mathcal Q|$, and apply the density bound for the owner--neighbor minor to~$\sum_h|U_h|$. Since each local profit is nonnegative, $g\ge0$ as well. Taking~$\kappa=\eta/(2W)$ and~$C_a=\eta\beta$ proves~\cref{eq:exchange-gain}.

Each owner finally broadcasts the seed for its chosen set, or a flag for the empty set, and a paired cluster relays this seed across its one internal edge if necessary.
The representatives then announce whether they are removed, and vertices of~$U_+$ announce whether a removed neighbor requires them to be added.
\end{proof}

\FloatBarrier
\subsection{The approximation bound}\label{sec:main-proof}

\begin{proof}[Proof of \Cref{thm:main}]
We first apply the exchange bound for any even degree threshold~$T\ge4a$ in \Cref{step:high-degree}. We will then choose~$T$ large enough to cover the excess in~$C_0$. By \Cref{lem:clusters}, the exchange clusters and their representatives satisfy the hypotheses of \Cref{lem:exchange}. The output~$C'$ is therefore a vertex cover, and the saving $g=|C_0|-|C'|$ is nonnegative.

\Cref{lem:base-bound} gives $|C_0|\le 2\tau(G)+|B|-(|A|+\lambda)$. If $|A|+\lambda\ge |B|$, then $|C'|\le|C_0|\le2\tau(G)$. In the remaining case, it suffices to save~$|B|$ vertices. We show that for sufficiently large~$T$, the leaders have enough exchange clusters to achieve this saving.

Suppose, then, that $|A|+\lambda<|B|$. Both terms are nonnegative, so $|A|<|B|$ and $\lambda<|B|$. Since $|H|=|A|+|B|$ and \Cref{lem:base-bound} gives $|U_+|\le2\lambda$, we have
\begin{equation}\label{eq:small-exceptional-sets}
 |H|<2|B|,\qquad |U_+|\le2\lambda<2|B|.
\end{equation}

To count the candidates near the leaders, put~$P=N_G(B)\cap(S\cup U_+)$, and let~$e_G(B,P)$ denote the number of edges between~$B$ and~$P$.
Each vertex of~$B$ has degree at least~$T$ and fewer than~$T/2$ neighbors in~$U_0$.
Its other neighbors lie in~$H$ or~$P$, and hence
\[
 \frac T2|B|
 \le 2|E(G[H])|+e_G(B,P)
 \le 2a|H|+a(|B|+|P|).
\]
In the first inequality we count each edge inside~$H$ at most twice and each edge from~$B$ to~$P$ once. In the second we apply the density bound to~$G[H]$ and to the bipartite subgraph between~$B$ and~$P$.
Rearranging gives $|P|\ge (T/(2a)-1)|B|-2|H|$. Substituting $|H|<2|B|$ from~\cref{eq:small-exceptional-sets} yields
\begin{equation}\label{eq:many-positive-neighbors}
 |P|\ge\left(\frac{T}{2a}-5\right)|B|.
\end{equation}

To pass from neighbors to clusters, we use the fact that every vertex of~$P$ outside~$U_+$ is a saturated neighbor of a leader and hence belongs to~$S_B$. This gives
\begin{align*}
 |\mathcal Q|
 &\overset{(1)}{\ge}\frac{|S_B|-2|U_+|}{3}\\
 &\overset{(2)}{\ge}\frac{|P|-3|U_+|}{3}\\
 &\overset{(3)}{\ge}\left(\frac{T}{6a}-\frac{11}{3}\right)|B|.
\end{align*}
Step~(1) is \Cref{lem:clusters}. For (2), we use $|S_B|\ge |P|-|U_+|$. For (3), substitute~\cref{eq:many-positive-neighbors} for~$|P|$ and $|U_+|\le2|B|$ from~\cref{eq:small-exceptional-sets}. The two losses in the numerator are at most $5|B|$ and~$6|B|$.

In the exchange bound~\cref{eq:exchange-gain}, the term $a(|B|+|U_+|)$ is at most $3a|B|$. Substituting this and the cluster count gives
\[
 g\ge \left[\kappa\left(\frac{T}{6a}-\frac{11}{3}\right)-C_a-3a\right]|B|.
\]
We choose an even~$T\ge4a$ for which the coefficient of~$|B|$ is at least one. Such a threshold depends only on~$a$, since $\kappa>0$ and both $\kappa$ and~$C_a$ depend only on~$a$. This gives the required saving $g\ge |B|$, and hence
\[
 |C'|=|C_0|-g\le \bigl(2\tau(G)+|B|-|A|-\lambda\bigr)-|B|\le2\tau(G).
\]

The algorithm runs the same local steps in both cases. Vertices announce their degree and load classes locally. \Cref{lem:packing,lem:clusters,lem:exchange} bound all remaining communication in terms of~$a$ and~$T$. Since~$T$ depends only on~$a$, the number of broadcast CONGEST rounds is~$\mathcal O_a(1)$.
\end{proof}

\section{Comparison with degree reduction}\label{sec:discussion}

How far can we get without the exchanges? We first bound the size of the initial cover using only the density of subgraphs. We then give a direct factor-two algorithm for forests and use a subdivided clique to explain where our proof for general graphs needs a bound on minors.

\subsection{The bound for bounded arboricity}\label{subsec:degree-reduction}

Degree reduction~\cite{Solomon2018} followed by a bounded-degree factor-two algorithm~\cite{AstrandEtAl2009,AstrandSuomela2010} already gives a $(2+\varepsilon)$ bound under a density assumption on subgraphs. We compare the size of this cover with the fractional optimum to identify the extra cost of selecting all high-degree vertices.

\begin{proposition}\label{prop:baseline}
Suppose that every subgraph~$J$ of~$G$ satisfies~$|E(J)|\le a|V(J)|$, where~$a$ is fixed.
For every fixed~$\varepsilon>0$, a deterministic constant-round broadcast CONGEST algorithm returns a vertex cover of size at most~$(2+\varepsilon)\tau(G)$.
The round bound may depend on~$a$ and~$\varepsilon$.
\end{proposition}

\begin{proof}
Choose a fixed integer~$T>\max\{a,2\}$ with~$a/(T-a)\le\varepsilon$. Let~$H$ be the set of vertices of degree at least~$T$, and put~$L=V(G)\setminus H$.
Select~$H$ and the saturated vertices of a maximal fractional matching on~$G[L]$. Every remaining edge has a saturated endpoint. If the matching has total weight~$Y$, its vertex loads sum to~$2Y$, so it has at most~$2Y$ saturated vertices. Since $Y\le\tau(G[L])$, the resulting cover has size at most~$|H|+2\tau(G[L])$.

To compare this estimate with~$2\tau(G)$, we use the half-integrality of the vertex-cover relaxation~\cite{NemhauserTrotter1974}. Choose an optimal fractional cover~$x$ of~$G$ with entries in~$\{0,1/2,1\}$. We give a short proof that such an optimum exists below. Its restriction to~$L$ is feasible on~$G[L]$, so
\[
 |H|+2\tau(G[L])\le |H|+2\sum_{v\in L}x_v
 =2\tau(G)+\sum_{h\in H}(1-2x_h).
\]
A vertex~$h$ contributes a positive term to this last sum only when~$x_h=0$, in which case it contributes one.

Put $H_0=\{h\in H:x_h=0\}$ and $V_1=\{v:x_v=1\}$. The cover constraint forces every neighbor of~$H_0$ to belong to~$V_1$. Each vertex in~$H_0$ has degree at least~$T$, so the bipartite subgraph between these sets gives
\[
 T|H_0|\le a\bigl(|H_0|+|V_1|\bigr).
\]
Since each vertex in~$V_1$ contributes one to~$\tau(G)$, we have~$|V_1|\le\tau(G)$. Rearranging the density bound and using the choice of~$T$ gives
\[
 |H_0|\le\frac{a}{T-a}|V_1|\le\varepsilon\tau(G).
\]
Thus $\sum_{h\in H}(1-2x_h)\le |H_0|\le\varepsilon\tau(G)$, and the cover has size at most $(2+\varepsilon)\tau(G)$.
The high-degree selection takes a constant number of broadcasts, and the remaining graph has a fixed maximum degree, which proves the round bound.

It remains to justify the choice of a half-integral optimum. Start with an optimal fractional cover and cap its coordinates at one.
For~$t\in(0,1/2)$, replace values below~$t$ by zero, values above~$1-t$ by one, and all other values by~$1/2$.
Each resulting vector is feasible, because a value below~$t$ can only be adjacent to a value above~$1-t$.
For $t$ uniform on $(0,1/2)$, a coordinate of value $b\le 1/2$ rounds to~$1/2$ with probability~$2b$ and otherwise to zero. A coordinate of value $b>1/2$ rounds to one with probability~$2b-1$ and otherwise to~$1/2$. In both cases the expected value is~$b$, so some rounded cover has cost at most the original optimum.
\end{proof}

The subdivided star illustrates the extra cost. In \Cref{fig:subdivided-star}, deleting~$h$ leaves~$k$ disjoint edges, so~$\tau(G-h)=k=\tau(G)$.
The degree-reduction estimate~$1+2k$ exceeds~$2\tau(G)$ by one.

\begin{proposition}\label{prop:chang-fractional}
Fix a graph~$F$ and a density bound~$a\ge1$ such that every $F$-minor-free graph belongs to~$\mathcal C_a$, and put~$c=\lfloor 2a\rfloor+1$.
There is a deterministic broadcast CONGEST algorithm that, on every $n$-vertex $F$-minor-free graph~$G$, returns a vertex cover~$C$ with
\[
 |C|\le (2-2/c^2)\tau(G)
\]
in~$\mathcal O(\log^* n)$ rounds.
\end{proposition}

\begin{proof}
Every nonempty subgraph has average degree at most~$2a$, so it has a vertex of degree less than~$c$. Deleting such vertices successively and coloring in reverse order gives a proper $c$-coloring.

We apply Hochbaum's rounding argument~\cite[Theorem~1]{Hochbaum1983}. In a half-integral optimum, keep every vertex of value one. Among the vertices of value~$1/2$, omit a largest color class and keep the rest. This covers every edge because neighbors of zero-valued vertices have value one and the omitted half-valued vertices are independent. If there are $m$ half-valued vertices, we keep at most $(1-1/c)m$ of them. They contribute $m/2$ to the fractional optimum, so the cover costs at most $(2-2/c)\tau(G)$.

Since $c\ge3$, we may take $\varepsilon=1/c$ in Chang's algorithm~\cite[Corollary~6.4 of the full version]{Chang2023}. In $\mathcal O(\log^*n)$ rounds it gives a cover of size at most
\[
 (1+1/c)\VC(G)\le (1+1/c)(2-2/c)\tau(G)=(2-2/c^2)\tau(G).
\]
We used the coloring to bound~$\VC(G)$ in terms of~$\tau(G)$. The algorithm does not need to compute it. The algorithm starts with a broadcast in which every vertex announces its identifier and whether it reaches the degree threshold in Solomon's reduction. Each subsequent CONGEST round runs on the bounded-degree induced subgraph and can be simulated by broadcasting a list of the addressed messages with their recipient identifiers. Since the degree bound is fixed, each list has size~$\mathcal O(\log n)$ bits.
\end{proof}

\FloatBarrier
\subsection{Forests and the role of minors}

Savage~\cite{Savage1982} showed that the nonleaf vertices of a depth-first search tree form a factor-two vertex cover. On a tree with at least three vertices, we may root the tree at any vertex of degree at least two. The nonleaf vertices are then exactly the vertices of degree at least two, so on forests a degree test suffices. We select all vertices of degree at least two and both endpoints of every component that is a single edge. This covers every edge, since an edge outside a single-edge component has a nonleaf endpoint. One broadcast of the vertex degrees suffices to make these choices.

To check the bound on a tree with at least three vertices, let~$C^*$ be a minimum vertex cover, and let~$I$ be the nonleaf vertices outside~$C^*$.
The set~$I$ is independent, and every vertex in it has at least two neighbors in~$C^*$.
The forest induced by~$I\cup C^*$ therefore has at least~$2|I|$ edges and at most~$|I|+|C^*|-1$ edges, so~$|I|\le|C^*|-1$.
The number of selected nonleaves is consequently at most~$2|C^*|-1$.
A single-edge component contributes exactly two vertices, which is twice its optimum, and an isolated vertex contributes zero.
By K\H{o}nig's theorem, a maximum matching in a forest has size~$\VC(G)$. Every fractional cover has weight at least the size of this matching, and a minimum vertex cover is itself feasible, so $\tau(G)=\VC(G)$. Summing the component bounds therefore gives at most~$2\tau(G)$ selected vertices.

For the general algorithm, the question is where the proof uses density after contraction. In \Cref{lem:eligible}, contracting the paths of decreasing owner identifiers bounds the number of candidates far from an eligible vertex. In \Cref{lem:exchange}, contracting each owner together with its eligible clusters bounds the total charge~$\sum_h|U_h|$ for added vertices.
To see why a density bound on subgraphs alone does not justify these counts, subdivide every edge of~$K_t$ once. Each edge of any subgraph~$J$ has exactly one subdivision vertex as an endpoint, and each such vertex has degree at most two. Hence $|E(J)|\le 2|V(J)|$. Contracting one incident edge at each subdivision vertex recovers~$K_t$, whose edge-to-vertex ratio is~$(t-1)/2$. The two minor counts therefore leave open the case of an exact factor two on all bounded-arboricity classes.

Our proof counts the vertices removed and added in each exchange. To extend it to weighted vertex cover, we would need a local profit bound comparing the total weight removed with the total weight added.

\paragraph*{AI methodology.}
Generative AI models were used in preparing this paper, including in the development of its proofs. The authors take full responsibility for the contents of this paper.

\Needspace{6\baselineskip}
\phantomsection

\end{document}